\documentclass[twocolumn, aps, prb, floatfix, superscriptaddress, longbibliography]{revtex4-2}

\usepackage[T1]{fontenc}
\usepackage{bm}
\usepackage{graphicx}
\usepackage[dvipsnames]{xcolor}
\usepackage{amsmath, amsfonts, amssymb, amsthm, dsfont}
\usepackage[colorlinks, breaklinks, linkcolor=Blue, citecolor=Blue, urlcolor=Blue]{hyperref}

\newcommand{\IPR}{\mathrm{IPR}}

\newcommand{\figfile}[1]{%
  \IfFileExists{#1}{\includegraphics[width=\linewidth]{#1}}{%
    \fbox{\parbox[c][0.45\linewidth][c]{0.95\linewidth}{\centering\small\textsf{Missing figure: \detokenize{#1}}}}}}

\begin{document}

\title{Page entanglement without ergodicity: exact results for sparse and multifractal random states}

\author{Giuseppe De Tomasi}
\affiliation{CeFEMA--LaPMET, Departamento de F\'{\i}sica, Instituto Superior T\'ecnico, Universidade de Lisboa, Portugal}
\author{Ivan M.\ Khaymovich}
\affiliation{Univ. Toulouse, CNRS, Laboratoire de Physique Th\'eorique, Toulouse, France}

\date{\today}

\begin{abstract}
In this work, we compute the entanglement of random non-ergodic fractal states, extending the results of [Phys. Rev. Lett. 124, 200602 (2020)]. For sparse random pure states, which are random on a support of $N^D$ out of $N$ configurations, and a generic bipartition, $N_A = N^{1/s}$, the state is almost maximally entangled, as Haar-random states, for $D > 1/s$, i.e.\ as long as its support is larger than the smaller subsystem, while for $D < 1/s$ its entanglement is bounded by the support. For instance, for a bipartition into two halves, $s = 2$, the R\'enyi entropies are $S_q \simeq \log N_A - \log C_q/(q-1)$ for $D > 1/2$, where $C_q$ are the Catalan numbers, and $S_q \simeq D \log N - \log q!/(q-1)$ for $D < 1/2$. 
Correspondingly, the entanglement spectrum crosses over from the Marchenko--Pastur law to an exponential distribution, and the von Neumann entropy from the Page value, $\log N_A - 1/2$, to $\simeq D \log N$, up to a constant set by the distribution of the amplitudes. 
Above the threshold, the entanglement is universal, i.e.\ independent of the distribution of the amplitudes, so that fractality is invisible to it. We then generalize these results to multifractal states, characterized by a set of fractal dimensions $D_q$, for which the purity interpolates between the Page value and the inverse participation ratio, $\mathbb{E}\, I_q \simeq C_q N_A^{-(q-1)} + \mathbb{E}\, \IPR_q$, with a threshold at $D_q = 1/2$ for the R\'enyi entropy of order $q$. Finally, we apply our results to the long-time saturation value of the entanglement of multifractal product states evolved by random permutation circuits.
\end{abstract}

\maketitle

\section{Introduction}
\label{sec:intro}

How entangled is a typical quantum state? For a pure state drawn uniformly at random from the Hilbert space of a bipartite system, $\mathcal{H}_A \otimes \mathcal{H}_B$ with dimensions $N_A \le N_B$, the answer is: almost maximally. The average purity of the reduced density matrix was computed by Lubkin~\cite{Lubkin1978,LloydPagels1988}, and the average entanglement entropy was conjectured by Page~\cite{Page1993}, to be $\log N_A - N_A/(2N_B)$ for $1 \ll N_A \le N_B$, a result later proved exactly~\cite{FoongKanno1994, SanchezRuiz1995, Sen1996}. Moreover, its fluctuations vanish for large systems~\cite{HaydenLeungWinter2006, Vivo2016, Wei2017}, so that almost all pure states are almost maximally entangled. This typicality of entanglement is at the heart of our understanding of thermalization in isolated quantum systems~\cite{Deutsch1991, Srednicki1994, DAlessio2016, Deutsch2018}: the rest of the system acts as a bath for a small subsystem, whose reduced density matrix is therefore close to the thermal one, a property dubbed canonical typicality~\cite{Popescu2006, Goldstein2006}. The volume-law entanglement of random states has thus become a benchmark for ergodicity, from the eigenstates of chaotic many-body Hamiltonians~\cite{DAlessio2016, VidmarRigol2017, BianchiPRXQ2022} to the states generated by random circuits~\cite{Hamma2012} and to quantum information~\cite{Elben2023}.

Physical states, however, are not uniformly random. Eigenstates of chaotic Hamiltonians deviate from the Page value because of conservation laws~\cite{VidmarRigol2017, BianchiPRXQ2022}, and states generated by local dynamics reach the volume law only at long times~\cite{Hamma2012}. Conversely, states supported on a small random subset of configurations are indistinguishable from Haar-random ones, yet only weakly entangled~\cite{Aaronson2022, GiurgicaTiron2023, Jeronimo2023}. Which features of a state control its entanglement is therefore a central question.

A particularly important class of non-typical states are non-ergodic extended (NEE) states. They occupy only a vanishing fraction of the configurations of a given basis, e.g.\ of the Fock space of a many-body system, and are characterized by anomalous fractal dimensions $0 < D_q < 1$. Such fractal, or more generally multifractal, states appear at the Anderson transition~\cite{Evers2008}, in random-matrix models~\cite{Mirlin1996, Kravtsov2015, DeTomasi2019SciPost, Khaymovich2020PRR, KhaymovichKravtsov2021, KutlinKhaymovich2024}, on random regular graphs and the Bethe lattice~\cite{DeLuca2014, Altshuler2016, Kravtsov2018, Bera2018}, in the Fock space of interacting many-body systems~\cite{AtasBogomolny2012, Luitz2014, Backer2019}, in many-body localized and weakly ergodic systems~\cite{DeLuca2013, Mace2019, DeTomasi2019PRB, GDT2021, TikhonovMirlin2021, Kliczkowski_2024, Nandkishore2015, Abanin2019}, in Josephson-junction arrays and quantum spin glasses~\cite{Pino2016, Kechedzhi2018, Smelyanskiy2020}, and in quantum circuits~\cite{Sierant2022, ClaeysDeTomasi2024}. 

The fractal dimensions also constrain the entanglement of non-ergodic states. In Ref.~\cite{Ivan_2020}, the exact bound $S_q \le \min(\log N_A, D_q \log N)$ was derived and tested on random states with a single fractal dimension $D$, the sparse random pure states (SRPS), which were found to saturate it. In particular, for the bipartition into two halves, the SRPS are as entangled as Haar-random states as long as $D > 1/2$, although they are non-ergodic. The entanglement of the SRPS, however, was obtained only at leading order, and these results leave several questions open. What are the exact moments of the reduced density matrix of the SRPS, including their prefactors? What happens exactly at the threshold, and how fast is the Page value approached above it? Is the entanglement of fractal states universal, i.e.\ independent of the distribution of the amplitudes, as the Page value is? And how do these results extend to genuinely multifractal states, characterized by a whole set of fractal dimensions $D_q$?

In this work, we answer these questions. \textit{Ergodic states are all alike, while each non-ergodic state is non-ergodic in its own way}: a state can occupy a vanishing fraction of the configurations by being confined to a small support, or by being spread over all of them with very inhomogeneous weights. We therefore consider two complementary ensembles, which capture these two mechanisms. The SRPS~\cite{Ivan_2020} are random states on a random support of $N^D$ configurations, with a single fractal dimension $D$. Multifractal states have full support, but their amplitudes are distributed according to a multifractal spectrum $f(\alpha)$, and are characterized by a whole set of fractal dimensions $D_q$.
For the SRPS, the reduced density matrix is a diluted Wishart matrix. We compute its moments exactly, for any order and any bipartition, with the method of $\Delta$-graphs developed for the Marchenko--Pastur law~\cite{Wachter1978, bai2010spectral}, and we extend the computation to multifractal states.

Our main results are the following. (i) The R\'enyi entropies of the SRPS are maximal for $D > 1/s$, where $N_A = N^{1/s}$ is the dimension of the smaller subsystem, and controlled by the support, $S_q \simeq D \log N$, for $D < 1/s$. The leading graphs are, respectively, the Catalan trees and a single ``melon'' graph. (ii) Exactly at the threshold, all tree graphs contribute, with a prefactor larger than both the Catalan number and $q!$. (iii) The spectrum of the reduced density matrix crosses over from the Marchenko--Pastur law to an exponential distribution, and the von Neumann entropy from the Page value, $\log N_A - 1/2$, to $D \log N + a_1$, where the constant $a_1$ depends on the distribution of the amplitudes, with $a_1 = -1 + \gamma_{\mathrm{E}}$ for Gaussian amplitudes. (iv) Above the threshold, the leading behavior is universal, i.e.\ independent of the distribution of the amplitudes, while below it depends on their moments; the corrections to the Page value scale as $N^{-(D - 1/2)}$. (v) For generic multifractal states, the purities interpolate between the Page value and the participation ratio, $\mathbb{E}\, I_q \simeq C_q N_A^{-(q-1)} + \mathbb{E}\, \IPR_q$, for any $q \ge 2$, with a threshold at $D_q = 1/2$: since $D_q$ decreases with $q$, a multifractal state can have maximal R\'enyi entropies of low order and non-maximal ones of high order. For $q = 2$, this formula reduces to the relation of Ref.~\cite{Giraud2009}. (vi) As an application, we evolve a multifractal strutured product state with a circuit of random two-qubit permutation and phase gates. The gates leave the fractal dimensions $D_q$ unchanged, while the entanglement grows and saturates at the value predicted by $S_q \simeq \min(\log N_A, D_q \log N)$.

The paper is organized as follows. In Sec.~\ref{sec:SRPS} we define the SRPS, and in Sec.~\ref{sec:observables} we discuss, as a warm-up, the fluctuations of local observables. In Sec.~\ref{sec:probes} we introduce the entanglement probes and recall the bounds on the entanglement of fractal states of Ref.~\cite{Ivan_2020}. In Sec.~\ref{sec:moments} we compute the moments of the reduced density matrix with $\Delta$-graphs, and in Sec.~\ref{sec:renyi} we derive the R\'enyi entropies, including the threshold. Section~\ref{sec:spectrum} is devoted to the spectrum of the reduced density matrix and to the von Neumann entropy, and Sec.~\ref{sec:universality} to the subleading corrections and to the universality of the results. In Sec.~\ref{sec:multifractal} we extend the results to multifractal states, and in Sec.~\ref{sec:application} we test our prediction on the long-time saturation value of random permutation circuits.  Final remarks and outlooks are in Sec.~\ref{sec:conclusions}. 

\section{Sparse random pure states}
\label{sec:SRPS}

We consider an $N$-dimensional Hilbert space with a fixed basis $\{|j\rangle\}$, e.g.\ the computational basis of $L$ qubits, $N = 2^L$. The SRPS~\cite{Ivan_2020} are
\begin{equation}
\label{eq:SRPS}
    |\psi_S\rangle \simeq \sum_{j=1}^{N} c_j\, |j\rangle , \qquad c_j = \frac{r_j\, g_j}{N^{D/2}} ,
\end{equation}
where $g_j = (x_j + i y_j)/\sqrt{2}$, with $x_j, y_j$ independent standard Gaussian variables, so that $\mathbb{E}|g_j|^2 = 1$, and the $r_j$ are i.i.d.\ Bernoulli variables, equal to one with probability $p = N^{D-1}$ and to zero otherwise. The SRPS are therefore random Gaussian states on a random support of $\sim N^D$ configurations. For $D = 1$ they are Gaussian random vectors, i.e.\ Haar-random states, while for $D \to 0$ they are supported on a few configurations, i.e.\ localized.

The amplitudes are scaled so that $\mathbb{E}\,\|\psi_S\|^2 = N p / N^D = 1$. The norm concentrates around one, $\|\psi_S\|^2 = 1 + \mathcal{O}(N^{-D/2})$ with probability exponentially close to one in $N^D$~\cite{GDT2026}, so that the states of Eq.~\eqref{eq:SRPS} can be treated as normalized at leading order. Their inverse participation ratios,
\begin{equation}
\label{eq:IPR}
    \IPR_q = \sum_{j=1}^{N} |c_j|^{2q} \sim N^{-\tau_q} , \qquad \tau_q = (q-1) D_q ,
\end{equation}
are $\mathbb{E}\, \IPR_q = N p\, q!/N^{qD} = q!\, N^{-(q-1)D}$, so that the SRPS have a single fractal dimension, $D_q = D$ for all $q$.

\section{Warm-up: fluctuations of observables}
\label{sec:observables}

Before discussing the entanglement, it is instructive to look at the expectation values of simple observables. For concreteness, we consider a system of $L$ qubits, so that $N = 2^L$. Since fractality is a basis-dependent property, observables that are diagonal and off-diagonal in the fractal basis behave very differently.

Let us first consider an observable diagonal in the computational basis, such as $Z_i$, for which $\langle Z_i \rangle = \sum_j z_j |c_j|^2$, with $z_j = \pm 1$. Its mean is the infinite-temperature value, $\mathbb{E}\langle Z_i \rangle = \operatorname{Tr}[Z_i]/N = 0$, but its fluctuations retain a memory of the sparsity of the state. Using $\mathbb{E}|c_j|^4 = 2p/N^{2D}$ and the independence of the amplitudes of different configurations,
\begin{equation}
\label{eq:var_diag}
\begin{split}
    \operatorname{Var} \langle Z_i \rangle &\simeq \sum_j \operatorname{Var}|c_j|^2
    = \frac{N (2p - p^2)}{N^{2D}} \\
    &= \frac{2 - p}{N^{D}} \simeq \mathbb{E}\, \IPR_2 .
\end{split}
\end{equation}
For $D < 1$, the fluctuations are therefore of order $N^{-D/2}$, parametrically larger than the value $N^{-1/2}$ predicted by the eigenstate thermalization hypothesis~\cite{Deutsch1991, Srednicki1994, DAlessio2016}: diagonal observables probe the participation ratio of the state~\cite{Ivan_2020}, and hence its fractal dimension, a phenomenon dubbed ergodicity fading~\cite{Kliczkowski_2024}. The same holds for any Pauli string built only from $\mathbb{I}_i$ and $Z_i$.

For observables that are off-diagonal in the fractal basis, such as $X_i$, the situation is different. In this case, $\langle X_i \rangle = \sum_j c^*_{\bar{j}} c_j$, where $|\bar{j}\rangle = X_i |j\rangle \neq |j\rangle$, so that again $\mathbb{E}\langle X_i\rangle = 0$, while the only non-vanishing pairing in the second moment gives
\begin{equation}
\label{eq:var_offdiag}
    \operatorname{Var}\langle X_i \rangle \simeq \sum_j \mathbb{E}|c_j|^2\, \mathbb{E}|c_{\bar{j}}|^2
    = N \Big( \frac{p}{N^{D}} \Big)^2 = \frac{1}{N} .
\end{equation}
Since $X_i$ always connects two different configurations, the sparsity exactly cancels against the scaling of the amplitudes, and the fluctuations decay as $N^{-1/2}$, independently of $D$, as for Haar-random states. The same holds for any Pauli string containing at least one $X_i$ or $Y_i$. A random Pauli string $P \neq \mathbb{I}$ is diagonal only with probability $(N - 1)/(N^2 - 1) = 1/(N+1)$, so that, on average over the Pauli strings, the fluctuations are Haar-like, $\mathbb{E}_P \operatorname{Var}\langle P \rangle \simeq 1/N$. Fractality is thus invisible to typical observables, and is detected only by the few observables that are diagonal in the fractal basis. As we show below, entanglement, which is a basis-dependent but non-local quantity, displays a sharp threshold between these two behaviors.

In Eqs.~\eqref{eq:var_diag} and~\eqref{eq:var_offdiag} we used the unnormalized states of Eq.~\eqref{eq:SRPS}. This is justified, although the fluctuations of the norm are of the same order as those of $\langle Z_i \rangle$, for the normalized state, $\langle Z_i \rangle/\|\psi_S\|^2 \simeq \langle Z_i \rangle - \mathbb{E}\langle Z_i \rangle\, f$, with $f = \|\psi_S\|^2 - 1$, so that the fluctuations of the norm enter only multiplied by the mean, which vanishes for the traceless observables $Z_i$ and $X_i$.
\section{Entanglement probes and fractal bounds}
\label{sec:probes}

We consider a bipartition of the Hilbert space, $\mathcal{H} = \mathcal{H}_A \otimes \mathcal{H}_B$, with $N = N_A N_B$, compatible with the fractal basis, $|j\rangle = |i\rangle |\alpha\rangle$, and write the amplitudes as $c_{i\alpha}$. Without loss of generality, $N_A \le N_B$, and we parametrize $N_A = N^{1/s}$, $N_B = N^{1 - 1/s}$, with $s \ge 2$. For example, for a system composed of
$L$ qubits and a subsystem of $L_A$ qubits, $s = L/L_A$. 

The reduced density matrix is $\rho_A = \operatorname{Tr}_B |\psi\rangle\langle\psi| = M M^\dagger$, with $M_{i\alpha} = c_{i\alpha}$ an $N_A \times N_B$ matrix, and its eigenvalues $\{\lambda_a\}$ are the squared Schmidt coefficients of the state. We characterize the entanglement by the purities and by the R\'enyi entropies,
\begin{equation}
\label{eq:Iq}
\begin{split}
    I_q &= \operatorname{Tr}\big[\rho_A^q\big] = \sum_{a} \lambda_a^q , \qquad
    S_q = \frac{\log I_q}{1 - q} ,
\end{split}
\end{equation}
which, for $q \to 1$, give the von Neumann entropy $S_1 = -\operatorname{Tr}[\rho_A \log \rho_A] = -\partial_q I_q |_{q=1}$. In terms of the amplitudes,
\begin{equation}
\label{eq:Iq_amplitudes}
    I_q = \sum_{i_1, \ldots, i_q} \sum_{\alpha_1, \ldots, \alpha_q} \prod_{u=1}^{q} c_{i_u \alpha_u}\, c^*_{i_{u+1} \alpha_u} , \qquad i_{q+1} \equiv i_1 .
\end{equation}
The reference values are those of Haar-random states, which we briefly recall. The average purity is exactly~\cite{Lubkin1978}
\begin{equation}
\label{eq:Lubkin}
    \mathbb{E}_{\mathrm{H}}\, I_2 = \frac{N_A + N_B}{N_A N_B + 1} ,
\end{equation}
and the average von Neumann entropy is given by the Page formula~\cite{Page1993, FoongKanno1994, SanchezRuiz1995, Sen1996},
\begin{equation}
\label{eq:Page}
    \mathbb{E}_{\mathrm{H}}\, S_1 
    \simeq \log N_A - \frac{N_A}{2 N_B} ,
\end{equation}
i.e.\ $\log N_A - 1/2$ for $N_A = N_B$. For $N \to \infty$ at fixed ratio $N_A/N_B$, the eigenvalues of $\rho_A$, rescaled by $N_A$, follow the Marchenko--Pastur law~\cite{MarchenkoPastur1967, ZyczkowskiSommers2001, bai2010spectral}, whose moments give~\cite{Giraud2007, Nadal2011} $\mathbb{E}_{\mathrm{H}}\, I_q \simeq C_q N_A^{-(q-1)}$ for $N_A = N_B$, with $C_q = \frac{1}{q+1}\binom{2q}{q}$ the Catalan numbers, and $\mathbb{E}_{\mathrm{H}}\, I_q \simeq N_A^{-(q-1)}$ for $N_A \ll N_B$. The fluctuations of the entanglement entropy vanish for large $N$, and are known exactly~\cite{Vivo2016, Wei2017, BianchiDona2019}: the Page value is typical~\cite{HaydenLeungWinter2006}, and its full distribution has been characterized as well~\cite{Nadal2011}. 

The R\'enyi entropies of any state obey two upper bounds as shown in Ref.~\cite{Ivan_2020}. The first one is set by the dimension of the subsystem. Since $\rho_A$ has at most $N_A$ non-zero eigenvalues, with $\sum_a \lambda_a = 1$, the Cauchy--Schwarz inequality gives $1 = (\sum_a \lambda_a)^2 \le N_A \sum_a \lambda_a^2$, i.e.\ $I_2 \ge 1/N_A$, and, more generally, by the H\"older inequality, $I_q \ge N_A^{-(q-1)}$, so that
\begin{equation}
\label{eq:bound_NA}
    S_q \le \log N_A .
\end{equation}
The second bound is set by the fractal dimensions of the state in the basis $\{|i\rangle|\alpha\rangle\}$. The purity is bounded from below by the diagonal elements of $\rho_A$, $(\rho_A)_{ii} = \sum_\alpha |c_{i\alpha}|^2$. For $q = 2$, this follows simply from $I_2 = \sum_{i, i'} |(\rho_A)_{ii'}|^2 \ge \sum_i (\rho_A)_{ii}^2$, which can be generalized for $q \ge 1$, $\sum_a \lambda_a^q \ge \sum_i (\rho_A)_{ii}^q$. In turn, since $(\sum_\alpha x_\alpha)^q \ge \sum_\alpha x_\alpha^q$ for $x_\alpha \ge 0$ and $q \ge 1$,
\begin{equation}
\label{eq:bound_chain}
    I_q \ge \sum_{i} \Big( \sum_\alpha |c_{i\alpha}|^2 \Big)^q \ge \sum_{i, \alpha} |c_{i\alpha}|^{2q} = \IPR_q ,
\end{equation}
i.e.\ the purity is bounded from below by the participation ratio of the state. 
With $\mathrm{IPR}_q \sim N^{-(q-1)D_q}$, this gives $S_q \le D_q \log N$, and, combining with Eq.~\eqref{eq:bound_NA},
\begin{equation}
    S_q \le \min\big( \log N_A,\, D_q \log N \big) , \qquad q \ge 1 ,
    \label{eq:bound}
\end{equation}
where, for $q = 1$, $D_1$ is the information dimension, defined by the participation entropy $-\sum_j |c_j|^2 \log |c_j|^2 \sim D_1 \log N$. A fractal state cannot be more entangled than a random state on its support: its entanglement is bounded by the size of the smaller subsystem or by the effective size $N^{D_q}$ of its support.

Importantly, the bound holds in any product basis $\{|i\rangle_A \otimes |\alpha\rangle_B\}$, whereas the entanglement is invariant under local unitaries $U_A \otimes U_B$, which change the IPR. It can therefore be tightened by minimizing $D_q$ over the product bases.
\section{Moments of the reduced density matrix}
\label{sec:moments}

\subsection{Setting}

For the SRPS, the amplitudes are $c_{i\alpha} = r_{i\alpha} g_{i\alpha}/N^{D/2}$, so that 
\begin{equation}
    \rho_A = M M^\dagger , \qquad M_{i\alpha} = c_{i\alpha} = \langle i, \alpha | \psi \rangle ,
\end{equation}
is a Wishart matrix with independent and diluted entries. We compute the annealed averages $\mathbb{E}\, I_q$ of Eq.~\eqref{eq:Iq_amplitudes}; as shown numerically below, the sample-to-sample fluctuations of $I_q$ are subleading, and annealed and quenched entropies coincide at leading order.
\begin{figure}[t]
    \centering
    \figfile{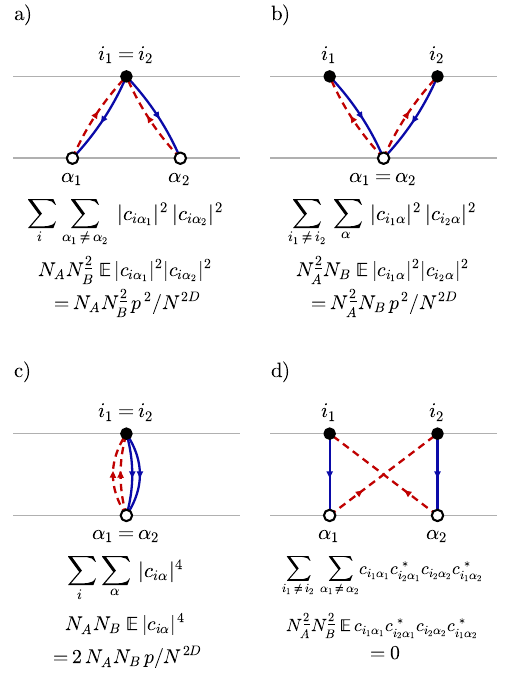}
    \caption{$\Delta$-graphs of the purity, $q = 2$, i.e.\ of the closed walk $i_1 \to \alpha_1 \to i_2 \to \alpha_2 \to i_1$. Below each graph: the corresponding terms of $I_2$, whose sum gives $I_2$, Eq.~\eqref{eq:I2_graphs}, and their average, as the number of index configurations, with $N^{\underline{v}} = N(N-1)\cdots(N-v+1)$, times the average of a single term. a), b) The two trees with $e_G = 2$ edges, each traversed once in each direction, corresponding to the two Wick pairings, $i_1 = i_2$ and $\alpha_1 = \alpha_2$; they give the Page value and dominate for $D > 1/2$. c) The melon, a single edge traversed twice in each direction, with $\mathbb{E}|g|^4 = 2$; it gives $\mathbb{E}\, \IPR_2$ and dominates for $D < 1/2$. d) With all indices distinct, every edge is traversed once, and the contribution vanishes after averaging.}
    \label{fig:delta_q2}
\end{figure}

\subsection{Purity, $q=2$} 
To oil the gears, we start with the simplest case, the purity ($q = 2$), which we also use to introduce the $\Delta$-graph representation.

For $q = 2$ and $D = 1$, Wick's theorem gives 
\begin{equation}
\begin{split}
    \mathbb{E}\, I_2 &= \frac{1}{N^2} \sum_{i,j,\alpha,\beta} \big( \delta_{ij} + \delta_{\alpha\beta} \big) \\
    &= \frac{N_A N_B^2 + N_A^2 N_B}{N^2} = \frac{N_A + N_B}{N},
\end{split}
\end{equation}

in the large-$N$ limit we obtain the Page value~\cite{Page1993}. For $D < 1$, the Bernoulli variables give a factor $p$ for each distinct entry of $M$, and
\begin{equation}
\label{eq:I2}
\begin{split}
    \mathbb{E}\, I_2 &= \frac{2}{N^{2D}} \Big[ N p + N (N_B - 1) p^2 \Big] \\
    &\simeq 2 N^{-D} + 2 N_B/N ,
\end{split}
\end{equation}
where for simplicity we took $N_A = N_B$, so that the two pairings give the same contribution. The first term, which comes from the same entry of $M$ appearing twice, is $\mathbb{E}\, \IPR_2$, and the second one is the Page value. The purity is therefore dominated by the Page value for $D > 1/2$, and by the participation ratio for $D < 1/2$~\cite{Ivan_2020}. 

Before proceeding, it is instructive to introduce the graphical representation of the purity that we will use later. The purity can be split into four kinds of terms,
\begin{equation}
\label{eq:I2_graphs}
\begin{split}
    I_2 ={}& \sum_{i} \sum_{\alpha_1 \neq \alpha_2} |c_{i\alpha_1}|^2\, |c_{i\alpha_2}|^2
    + \sum_{i_1 \neq i_2} \sum_{\alpha} |c_{i_1\alpha}|^2\, |c_{i_2\alpha}|^2 \\
    & + \sum_{i} \sum_{\alpha} |c_{i\alpha}|^4
    + \sum_{i_1 \neq i_2} \sum_{\alpha_1 \neq \alpha_2} c_{i_1\alpha_1}\, c^*_{i_2\alpha_1}\, c_{i_2\alpha_2}\, c^*_{i_1\alpha_2} ,
\end{split}
\end{equation}
which can be represented graphically as in Fig.~\ref{fig:delta_q2}.  The first two terms, Fig.~\ref{fig:delta_q2}~a) and b), give $N_A N_B (N_B - 1)\, p^2/N^{2D}$ and $N_A (N_A - 1) N_B\, p^2/N^{2D}$, respectively, i.e.\ the same contribution for $N_A = N_B$. The ``melon'' term, Fig.~\ref{fig:delta_q2}~c), in which the same entry appears twice, gives $2 N_A N_B\, p/N^{2D} = 2 N^{-D} = \mathbb{E}\, \IPR_2$. Finally, the last term contains four different entries, and vanishes after averaging, Fig.~\ref{fig:delta_q2}~d).

In the thermodynamic limit and for $N_A = N_B$, the first two terms dominate for $D > 1/2$, giving the Page value, while the melon term dominates for $D < 1/2$; at $D = 1/2$ the three terms are of the same order. For $N_A < N_B$, instead, only the first term dominates for $D > 1/s$, with $N_A = N^{1/s}$, giving $\mathbb{E}\, I_2 \simeq 1/N_A$, and the melon again for $D < 1/s$. As we show below, this structure is general, and holds for any order $q$.

\subsection{$\Delta$-graphs}

\begin{figure}[t]
    \centering
    \figfile{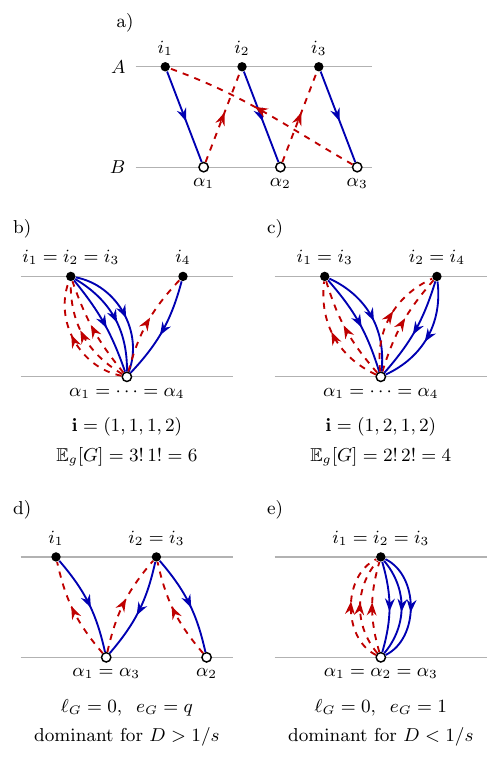}
    \caption{Examples of $\Delta$-graphs. The vertices on the upper (lower) line are the distinct indices $i_u$ of subsystem $A$ ($\alpha_u$ of subsystem $B$). Each down edge $i_u \to \alpha_u$ (solid blue) represents an amplitude $c_{i_u \alpha_u}$, and each up edge $\alpha_u \to i_{u+1}$ (dashed red) an amplitude $c^*_{i_{u+1} \alpha_u}$, with $i_{q+1} \equiv i_1$, so that each term of $I_q$ corresponds to a closed walk of $2q$ edges alternating between the two lines. a) A generic graph for $q = 3$ with all indices distinct, in which every edge is traversed once; its contribution vanishes after averaging. b), c) Two canonical graphs for $q = 4$, $\mathbf{i} = (1,1,1,2)$ and $\mathbf{i} = (1,2,1,2)$, both with $\boldsymbol{\alpha} = (1,1,1,1)$: they have the same skeleton, but different multiplicities of its edges, and hence different weights $\mathbb{E}_g[G]$. d) A tree skeleton for $q = 3$, $\ell_G = 0$, with $e_G = q$ distinct edges, each traversed once in each direction, which dominates $\mathbb{E}\, I_q$ for $D > 1/s$, with weight $\mathbb{E}_g[G] = 1$; there are $C_q$ such canonical graphs. e) The melon graph, $\ell_G = 0$, with a single edge, $e_G = 1$, traversed $q$ times in each direction, which dominates for $D < 1/s$, with weight $\mathbb{E}_g[G] = q!$.}
    \label{fig:delta_graphs}
\end{figure}

The average of Eq.~\eqref{eq:Iq_amplitudes} is the $q$-th moment of a diluted Wishart matrix, and we compute it following the combinatorial proof of the Marchenko--Pastur law, based on $\Delta$-graphs~\cite{Wachter1978, bai2010spectral}. Each index configuration $\mathbf{i} = (i_1, \ldots, i_q)$, $\boldsymbol{\alpha} = (\alpha_1, \ldots, \alpha_q)$, with repeated indices allowed, is represented by a graph $G(\mathbf{i}, \boldsymbol{\alpha})$. Its vertices are the distinct values of the $i_u$ and of the $\alpha_u$, on two parallel lines associated with the subsystems $A$ and $B$, see~\ref{fig:delta_graphs}~a). A down edge $i_u \to \alpha_u$ represents $c_{i_u \alpha_u}$, and an up edge $\alpha_u \to i_{u+1}$ represents $c^*_{i_{u+1} \alpha_u}$. Each term of the trace thus corresponds to a closed walk $i_1 \to \alpha_1 \to i_2 \to \cdots \to i_q \to \alpha_q \to i_1$ of $2q$ edges, alternating between the two lines, see Fig.~\ref{fig:delta_graphs}~a). Edges joining the same pair of vertices are called coincident, and correspond to the same entry $c_{i\alpha}$, appearing as $c_{i\alpha}$ (down edge) or $c^*_{i\alpha}$ (up edge). Identifying coincident edges yields a simple bipartite graph, the skeleton of $G$, $sk(G)$.

Since $\mathbb{E}[g_{i\alpha}] = 0$, and the phases of the amplitudes are random, every down edge must coincide with at least one up edge, and, more precisely, each distinct edge of the skeleton must be traversed the same number of times $m_e \ge 1$ in the two directions; otherwise the contribution vanishes, as for the graph of Fig.~\ref{fig:delta_graphs}~a). Denoting by $v_A$ and $v_B$ the numbers of vertices on the two lines and by $e_G$ the number of edges of the skeleton, we have $e_G \le q$, and, since the skeleton is connected,
\begin{equation}
    v_A + v_B = e_G + 1 - \ell_G ,
\end{equation}
where $\ell_G \ge 0$ is the number of independent cycles of the skeleton; trees have $\ell_G = 0$.

To write $\mathbb{E}\, I_q$ as a sum over graphs, we associate to each index configuration its canonical graph~\cite{bai2010spectral}, obtained by relabeling the indices in the order in which they first appear along the walk: the first index on the $A$ line is labeled $1$, the next distinct one $2$, and so on, and similarly on the $B$ line. For instance, $(i_1, i_2, i_3) = (7, 3, 7)$ is mapped to $(1, 2, 1)$. Two index configurations have the same canonical graph if and only if their indices have the same coincidences, so that, after averaging, they give the same contribution. The canonical graph fixes the whole walk, i.e.\ not only the skeleton, but also the multiplicities of its edges and the order in which they are traversed. This is important, since different walks on the same skeleton can have different weights: the canonical graphs of Fig.~\ref{fig:delta_graphs}~b), c) have the same skeleton, but weights $3!\,1! = 6$ and $2!\,2! = 4$, respectively. A canonical graph with $v_A$ and $v_B$ labels is realized by $N_A^{\underline{v_A}} N_B^{\underline{v_B}}$ index configurations, where $N^{\underline{v}} = N(N-1)\cdots(N-v+1)$, so that
\begin{equation}
\label{eq:Iq_graphs}
    \mathbb{E}\, I_q = \frac{1}{N^{qD}} \sum_{G} N_A^{\underline{v_A}}\, N_B^{\underline{v_B}}\; p^{e_G}\, \mathbb{E}_g[G] .
\end{equation}
Here we used that the Gaussian and Bernoulli variables are independent, and that, since $r_{i\alpha}^m = r_{i\alpha}$, each distinct edge contributes a single factor $p$, independently of its multiplicity. The Gaussian weight is
\begin{equation}
\label{eq:weight}
    \mathbb{E}_g[G] = \prod_{e \in \mathrm{sk}(G)} \mathbb{E}|g|^{2 m_e} = \prod_{e \in \mathrm{sk}(G)} m_e! ,
\end{equation}
and does not depend on $N$. Equation~\eqref{eq:Iq_graphs} is exact, at the order of the norm concentration~\cite{GDT2026}, for any $q$, $D$, and bipartition.

Using $p = N^{D-1}$, $N_A^{\underline{v_A}} \simeq N^{v_A/s}$, and $N_B^{\underline{v_B}} \simeq N^{(1 - 1/s) v_B}$, each graph contributes $\mathbb{E}_g[G]\, N^{-\chi_G}$, with
\begin{equation}
\label{eq:chi_s}
    \chi_G = - \frac{v_A}{s} - \Big(1 - \frac{1}{s}\Big) v_B + (1 - D)\, e_G + D q .
\end{equation}
Eliminating $v_B$ with $v_A + v_B = e_G + 1 - \ell_G$,
\begin{equation}
\label{eq:chi_general}
\begin{split}
    \chi_G = {}& \Big(1 - \frac{1}{s}\Big) (\ell_G - 1) + \Big(\frac{1}{s} - D\Big) e_G \\
    & + \Big(1 - \frac{2}{s}\Big) v_A + D q .
\end{split}
\end{equation}
The leading behavior of $\mathbb{E}\, I_q$ is given by the graphs with the smallest $\chi_G$. Since the coefficient of $\ell_G$ is positive, the leading skeletons are always trees, $\ell_G = 0$.

Let's start with the symmetric bipartition, $s = 2$. In this case
\begin{equation}
\label{eq:chi_bipartite}
    \chi_G = \frac{\ell_G - 1}{2} + \Big(\frac{1}{2} - D\Big) e_G + D q .
\end{equation}
For $D > 1/2$, the coefficient of $e_G$ is negative, and $\chi_G$ is minimized by the trees with the maximal number of edges, $e_G = q$, each traversed once in each direction, Fig.~\ref{fig:delta_graphs}~d). This gives $\chi_G = (q - 1)/2$. There are $C_q = \frac{1}{q+1}\binom{2q}{q}$ such canonical graphs, the Catalan number~\cite{bai2010spectral}, each with weight $\mathbb{E}_g[G] = 1$, so that
\begin{equation}
    \mathbb{E}\, I_q \simeq C_q\, N_A^{-(q-1)} , \qquad D > 1/2 ,
\end{equation}
exactly as for Haar-random states. For $D < 1/2$, instead, the coefficient of $e_G$ is positive, and $\chi_G$ is minimized by the single-edge tree, $e_G = 1$, traversed $q$ times in each direction: the melon graph of Fig.~\ref{fig:delta_graphs}~e), with two vertices joined by $q$ down and $q$ up edges. This gives $\chi_G = D(q - 1)$, and, since the melon graph is unique with weight $\mathbb{E}|g|^{2q} = q!$,
\begin{equation}
    \mathbb{E}\, I_q \simeq q!\, N^{-D(q-1)} = \mathbb{E}\, \IPR_q , \qquad D < 1/2 .
\end{equation}
In this regime the purity coincides with the participation ratio: the reduced density matrix is dominated by the configurations of the support, each of which contributes a separate eigenvalue, see Sec.~\ref{sec:spectrum}.

For asymmetric bipartitions, $s > 2$, the coefficient of $v_A$ in Eq.~\eqref{eq:chi_general} is also positive, so that the leading trees have $v_A = 1$, i.e.\ they are stars centered on a single vertex of the smaller subsystem. For $D > 1/s$, $\chi_G$ is minimized by $e_G = q$, and the only such graph is the star with $q$ distinct edges, so that $\chi_G = (q-1)/s$ and $\mathbb{E}\, I_q \simeq N_A^{-(q-1)}$, the Page value for $N_A \ll N_B$. For $D < 1/s$, the leading graph is again the melon, $\chi_G = D(q-1)$, and $\mathbb{E}\, I_q \simeq q!\, N^{-D(q-1)}$.

\section{R\'enyi entropies}
\label{sec:renyi}

\begin{figure}[t]
    \centering
    \figfile{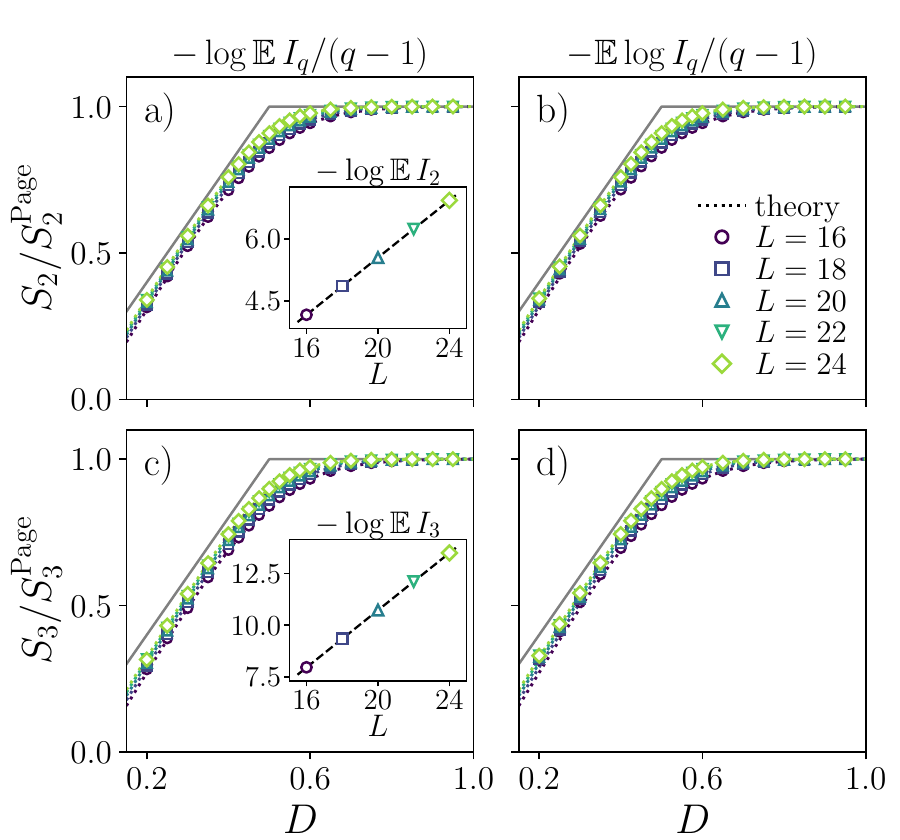}
    \caption{R\'enyi entanglement entropies of the SRPS for the bipartition $N_A = N_B = \sqrt{N}$, with $N = 2^L$, as a function of $D$ for several values of $L$. Top row: $q = 2$; bottom row: $q = 3$. a), c) Annealed entropy, $-\log \mathbb{E}\, I_q/(q-1)$; b), d) quenched entropy, $-\mathbb{E} \log I_q/(q-1)$. All entropies are normalized by the Page value $S_q^{\mathrm{Page}} = -\log \mathbb{E}_{\mathrm{H}} I_q/(q-1)$ of Haar-random states at the same $L$. Dotted lines (same color for each $L$): Eq.~\eqref{eq:ENT}; gray line: asymptotic result $\min(2D, 1)$ for $N \to \infty$. Insets: $-\log \mathbb{E}\, I_q$ at $D = 1/2$ as a function of $L$; dashed line: tree-sum prediction, Eq.~\eqref{eq:Iq_Dhalf}, $\mathbb{E}\, I_q = b_q\, N^{-(q-1)/2}$, with $b_2 = 4$ and $b_3 = 23$.}
    \label{fig:Bip_Ent}
\end{figure}

Collecting the results of the previous section, the R\'enyi entropies $S_q = \frac{1}{1-q} \log \mathbb{E}\, I_q$ read, at leading order,
\begin{equation}
\label{eq:ENT}
    S_q \simeq
    \begin{cases}
        \log N_A - \dfrac{\log c_q}{q - 1} , & D > 1/s , \\[3mm]
        D \log N - \dfrac{\log q!}{q - 1} , & D < 1/s ,
    \end{cases}
\end{equation}
with $c_q = C_q$ for $s = 2$ and $c_q = 1$ for $s > 2$. Thus, $S_q \simeq \min(\log N_A, D \log N)$: the entanglement is bounded either by the dimension of the smaller subsystem or by the effective support $N^D$ of the state, and it saturates the smaller of the two bounds~\cite{Ivan_2020}. For $D > 1/s$, the fractal states are maximally entangled, as Haar-random states, although they are non-ergodic: the entanglement does not detect their fractality.

\begin{figure}[t]
    \centering
    \figfile{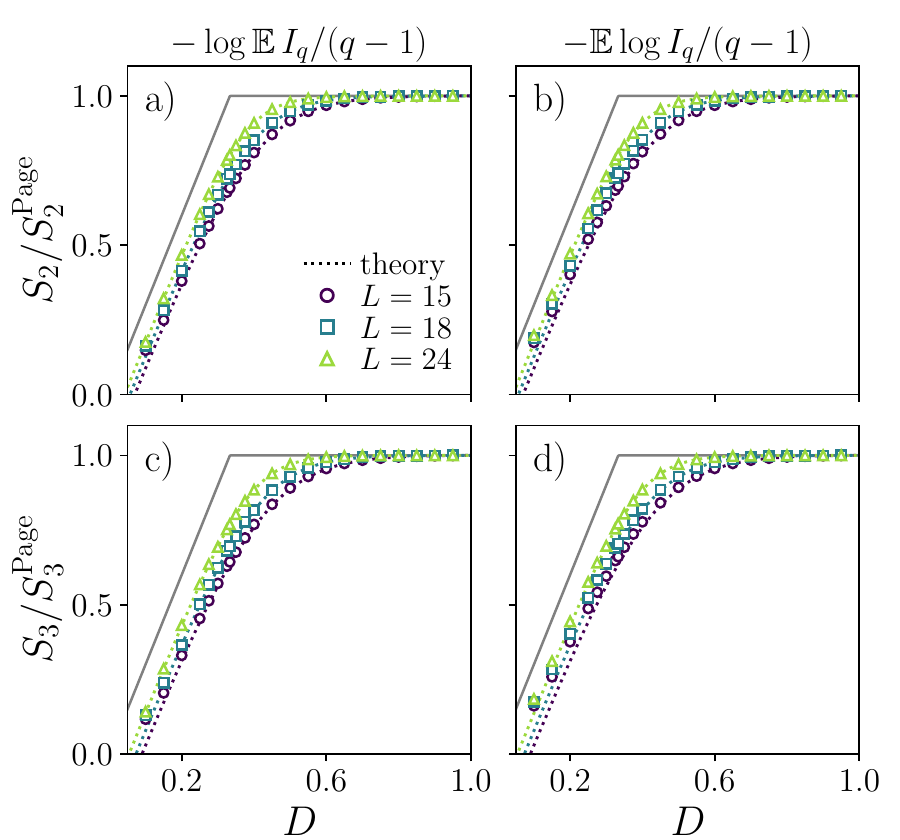}
    \caption{Same as Fig.~\ref{fig:Bip_Ent}, for the bipartition $N_A = N^{1/3}$. Entropies normalized by the Page value with the same $N_A$; dotted lines: Eq.~\eqref{eq:ENT} for $s = 3$; gray line: asymptotic result $\min(3D, 1)$.}
    \label{fig:Tri_Ent}
\end{figure}

Figures~\ref{fig:Bip_Ent} a), c) and~\ref{fig:Tri_Ent} a, c) show the R\'enyi entropies with $q = 2$ and $q = 3$, normalized by the Page value, for the bipartitions $N_A = N^{1/2}$ and $N_A = N^{1/3}$, respectively. The numerical data agree with Eq.~\eqref{eq:ENT} and converge to the limiting curve (solid gray line) for $N \to \infty$. 

Exactly at $D = 1/s$, the coefficient of $e_G$ in Eq.~\eqref{eq:chi_general} vanishes, and all the trees with the minimal $v_A$ contribute at the same order. For the symmetric bipartition, $\chi_G = (\ell_G - 1)/2 + q/2$ is independent of $e_G$, and all the trees, with any number of edges, contribute, each weighted by its Gaussian average,
\begin{equation}
\label{eq:Iq_Dhalf}
    \mathbb{E}\, I_q \big|_{D = 1/2,\, s = 2} \simeq b_q\, N^{-(q-1)/2} ,
    \qquad b_q = \sum_{G\,:\,\ell_G = 0} \mathbb{E}_g[G] .
\end{equation}
For $q = 1, 2, 3, 4, 5$, the sum takes the values $b_q = 1, 4, 23, 166, 1412$. Since it contains the Catalan trees with $e_G = q$, which give $C_q$, the melon graph, which gives $q!$, and all the trees with intermediate $e_G$, it is larger than both $C_q$ and $q!$. We are not aware of a closed form for $b_q$. The insets of Fig.~\ref{fig:Bip_Ent}~a), c) confirm the predictions $\mathbb{E}\, I_2 = 4\, N_A^{-1}$ and $\mathbb{E}\, I_3 = 23\, N_A^{-2}$ at $D = 1/2$.

As shown in Figs.~\ref{fig:Bip_Ent}~b), d) and~\ref{fig:Tri_Ent}~b), d), the annealed and the quenched entropies are close to each other, which shows that the sample-to-sample fluctuations of $I_q$ are subleading. This can be understood with the replica trick,
\begin{equation}
\label{eq:replica}
    \mathbb{E} \log I_q = \lim_{n \to 0} \frac{\mathbb{E}\, I_q^n - 1}{n} .
\end{equation}
The moments $\mathbb{E}\, I_q^n$ can be computed with the $\Delta$-graphs of $n$ copies of $I_q$. The leading graphs are disconnected, i.e.\ they do not share any entry between different copies, and factorize, while the connected graphs, which give the fluctuations, are suppressed by a negative power of $N$. Therefore, $\mathbb{E}\, I_q^n = (\mathbb{E}\, I_q)^n\, [1 + o(1)]$, and, taking the limit $N \to \infty$ before $n \to 0$, Eq.~\eqref{eq:replica} gives $\mathbb{E} \log I_q = \log \mathbb{E}\, I_q + o(1)$: the annealed and the quenched entropies coincide at leading order, including the constant terms.
\section{Spectrum of the reduced density matrix and von Neumann entropy}
\label{sec:spectrum}

\begin{figure}[t]
    \centering
    \figfile{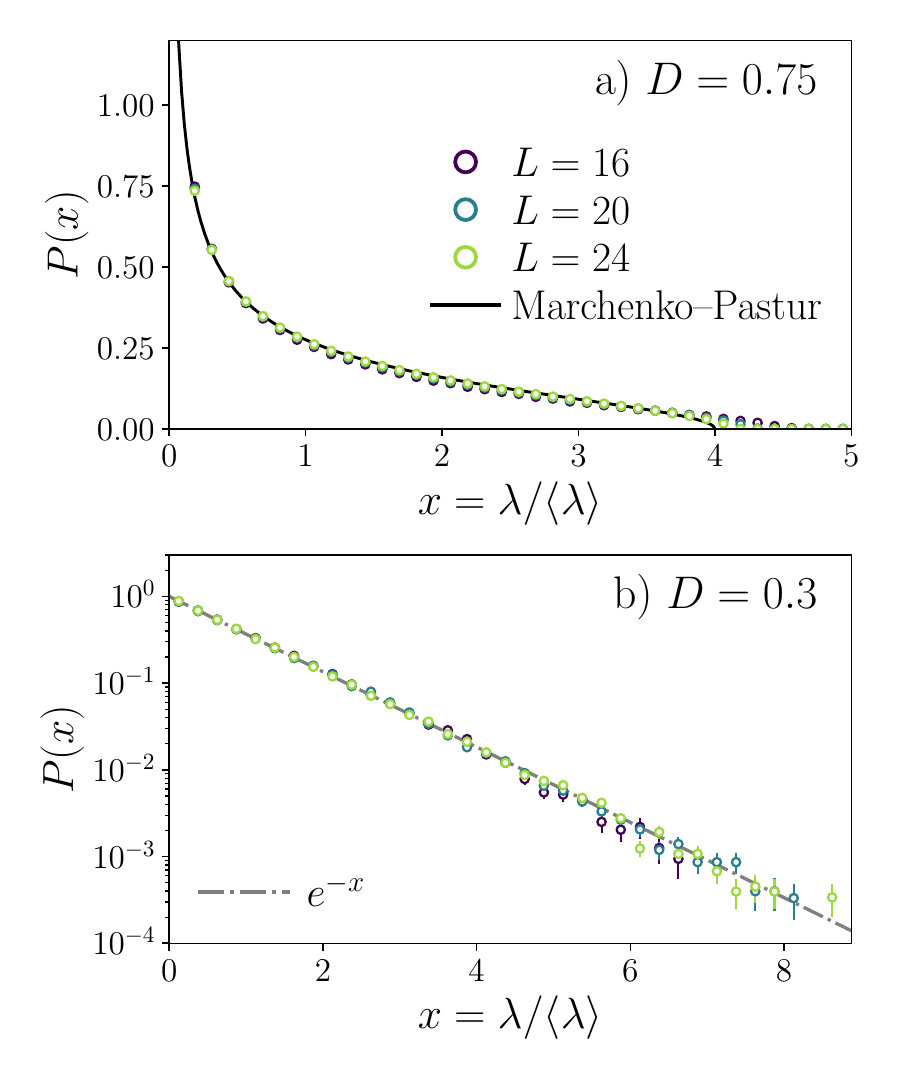}
    \caption{Distribution of the non-zero eigenvalues $\lambda$ of the reduced density matrix of the SRPS, for $N_A = N_B = N^{1/2}$ and $L = 16, 20, 24$, rescaled in each realization by their mean $\langle\lambda\rangle$. a) $D = 0.75 > 1/2$: Marchenko--Pastur law, $P(x) = \frac{1}{2\pi}\sqrt{(4-x)/x}$ (solid line). b) $D = 0.3 < 1/2$: exponential distribution, $P(x) = e^{-x}$ (dashed line).}
    \label{fig:MP_exp}
\end{figure}

The moments of the previous sections determine the spectrum of the reduced density matrix. For $N_A = N_B$ and $D > 1/2$, the rescaled moments are the Catalan numbers, $N_A^{q-1} \mathbb{E}\, I_q \to C_q$, as for Haar-random states. Since the Catalan numbers are the moments of the Marchenko--Pastur law~\cite{bai2010spectral}, the eigenvalues of $\rho_A$ are distributed as
\begin{equation}
    P(\lambda) = \frac{N_A}{2\pi} \sqrt{\frac{4 - N_A \lambda}{N_A \lambda}} , \qquad \lambda \in \Big[0, \frac{4}{N_A}\Big] .
\end{equation}
For $D < 1/2$, instead, only $\sim N^D \ll N_A$ eigenvalues are non-zero. Rescaling them as $x = N^D \lambda$, their moments are the factorials,
\begin{equation}
    \frac{1}{N^D} \sum_i x_i^q = N^{D(q-1)}\, I_q \simeq q! = \int_0^\infty dx\, x^q e^{-x} .
\end{equation}
Since the factorials uniquely determine the exponential distribution, the non-zero eigenvalues are exponentially distributed, $P(\lambda) = N^D e^{-N^D \lambda}$. Figure~\ref{fig:MP_exp} confirms both behaviors, for $D>1/2$ in pannel a) and in b) for $D<1/2$.

\begin{figure}[t]
    \centering
    \figfile{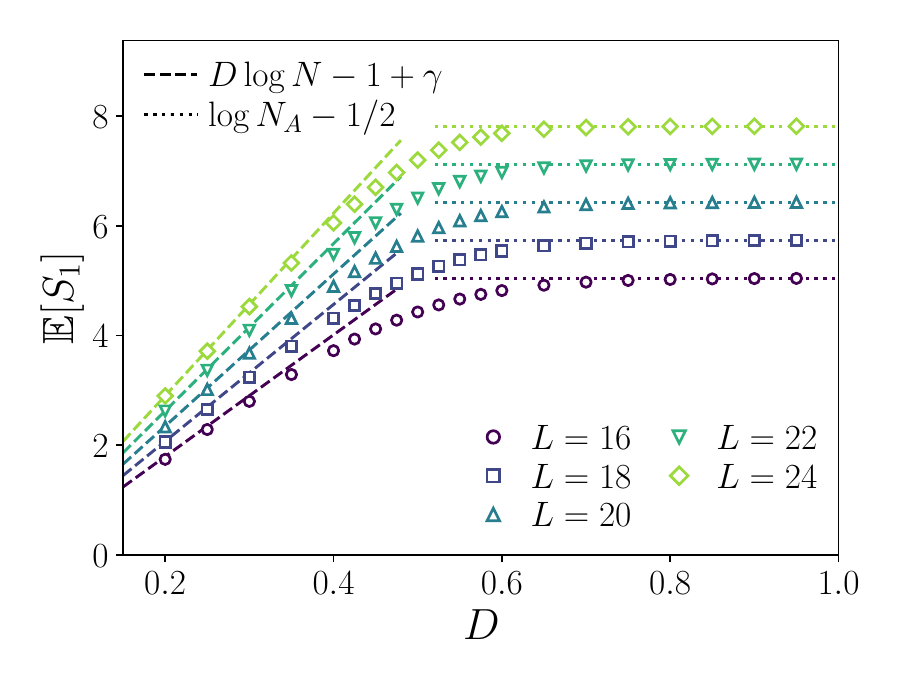}
    \caption{Average von Neumann entropy $\mathbb{E}[S_1]$ of the SRPS for $N_A = N_B = \sqrt{N}$, as a function of $D$, for $L = 16, 18, 20, 22, 24$. Dashed and dotted lines (same color for each $L$): Eq.~\eqref{eq:Von_2}, $\mathbb{E}[S_1] = D \log N - 1 + \gamma_{\mathrm{E}}$, for $D < 1/2$, and Eq.~\eqref{eq:Von_1}, $\mathbb{E}[S_1] = \log N_A - 1/2$, for $D > 1/2$.}
    \label{fig:Von}
\end{figure}

The von Neumann entropy follows from the analytic continuation of the moments to $q \to 1$ and using
$S_1 -\partial_q I_q|_{q=1}$.

For $D > 1/2$, using $\partial_q \log C_q = 2\psi(2q+1) - \psi(q+1) - \psi(q+2)$, with $\psi$ the digamma function, and $\psi(x + 1) = \psi(x) + 1/x$,
\begin{equation}
\label{eq:Von_1}
    \mathbb{E}[S_1] = -\partial_q \Big[ C_q\, N_A^{-(q-1)} \Big]_{q=1} = \log N_A - \frac{1}{2} ,
\end{equation}
which is the Page value for $N_A = N_B$~\cite{Page1993}. For $D < 1/2$, using $\partial_q\, q!\,|_{q=1} = \psi(2) = 1 - \gamma_{\mathrm{E}}$,
\begin{equation}
\label{eq:Von_2}
    \mathbb{E}[S_1] = -\partial_q \Big[ q!\, N^{-(q-1)D} \Big]_{q=1} = D \log N - 1 + \gamma_{\mathrm{E}} ,
\end{equation}
which is the entropy of $N^D$ exponentially distributed eigenvalues. Figure~\ref{fig:Von} shows that the numerical data agree with these predictions on both sides of the threshold.

\section{Subleading corrections, universality and fluctuations}
\label{sec:universality}

The subleading corrections to $\mathbb{E}\, I_q$ can be read off from Eq.~\eqref{eq:chi_general}. For the symmetric bipartition and $D > 1/2$, the next graphs have either $e_G = q - 1$ and $\ell_G = 0$, or $e_G = q$ and $\ell_G = 1$, with exponents $\chi_G = (q-1)/2 + (D - 1/2)$ and $\chi_G = q/2$, respectively. For $D = 1$ the two are of the same order, while for $1/2 < D < 1$ the first one dominates: the leading corrections to the Page value scale as $N^{-(D - 1/2)}$ relative to the leading term, and therefore depend on the fractal dimension, and become large close to the threshold. For $D < 1/2$, the leading corrections come from the trees with $e_G = 2$, with $\chi_G = D(q-2) + 1/2$, i.e.\ a relative correction $N^{-(1/2 - D)}$.

The Gaussian nature of the amplitudes entered the derivation only through the weights of Eq.~\eqref{eq:weight}. We can therefore replace the $g_j$ by generic i.i.d.\ complex random variables $a_j$ with random phases and finite absolute moments $\mu_q = \mathbb{E}|a_j|^{2q}$, normalized as $\mu_1 = 1$. The weights then become $\mathbb{E}_a[G] = \prod_{e} \mu_{m_e}$. For $D > 1/s$, the leading trees have all $m_e = 1$, so that their weight is $\mu_1^q = 1$, and $\mathbb{E}\, I_q \simeq C_q N_A^{-(q-1)}$ is universal, i.e.\ independent of the distribution of the amplitudes. In particular, the von Neumann entropy keeps the Page value $\log N_A - 1/2$. For $D < 1/s$, instead, the melon graph has weight $\mu_q$, and
\begin{equation}
    \mathbb{E}\, I_q \simeq \mu_q\, N^{-(q-1)D} ,
\end{equation}
so that the prefactor depends on the distribution. Continuing $\mu_q$ to real $q$, with $\partial_q \mu_q |_{q=1} = \mathbb{E}\big[|a_j|^2 \log |a_j|^2\big]$,
\begin{equation}
    \mathbb{E}[S_1] \simeq D \log N - \mathbb{E}\big[ |a_j|^2 \log |a_j|^2 \big] ,
\end{equation}
which reduces to Eq.~\eqref{eq:Von_2} for Gaussian amplitudes, since $\mathbb{E}\big[|g_j|^2 \log |g_j|^2\big] = 1 - \gamma_{\mathrm{E}}$. At the threshold, all the trees contribute with weights $\prod_e \mu_{m_e}$, and the prefactor of Eq.~\eqref{eq:Iq_Dhalf} is not universal either. Thus, the entanglement of fractal states is universal above the threshold, where it coincides with that of Haar-random states, and depends on the details of the state below it, where it is controlled by the participation ratio. The distribution of the amplitudes also enters the subleading corrections: for instance, for $D = 1$ and the symmetric bipartition, the graphs with one edge traversed twice, with weight $\mu_2$, contribute to the leading correction to the Page value, together with the graphs with one cycle, so that states with flat amplitudes, $\mu_2 = 1$, are slightly more entangled than Gaussian ones, $\mu_2 = 2$, consistently with Ref.~\cite{Giraud2009} and with the numerical observation that random states with equal moduli are, on average, more entangled than Haar-random states~\cite{Trotta2026}.

Finally, we now turn to the fluctuations of $I_q$. Unlike the mean, they require the fluctuations of the norm. The SRPS are normalized only on average, $\|\psi\|^2 = 1 + f$, with $f = \sum_j \big(|c_j|^2 - \mathbb{E}|c_j|^2\big)$ and $\mathrm{Var}\, f = (2-p)\, N^{-D}$, and the purity of the normalized state is
\begin{equation}
    \hat I_q = \frac{I_q}{\|\psi\|^{2q}} = \frac{I_q}{(1+f)^q} = I_q \Big[ 1 - q f + \frac{q(q+1)}{2} f^2 + O(f^3) \Big] .
\end{equation}
For the mean, the norm gives only relative corrections of order $N^{-D}$, which we have neglected so far. For the variance, instead, the norm enters at leading order: expanding to first order in the small $f$,
\begin{equation}
    \mathrm{Var}\, \hat I_q \simeq \mathrm{Var}\, I_q - 2q\, \mathbb{E}\, I_q\, \mathrm{Cov}(I_q, f) + q^2 (\mathbb{E}\, I_q)^2\, \mathrm{Var}\, f ,
    \label{eq:var_norm}
\end{equation}
where the last two terms are of the same order as the first. 

We did not manage to extend the $\Delta$-graph technique to the variance for generic $q$, since both copies of $I_q$ and their coupling to the norm have to be taken into account. For $q = 2$, however, the computation can still be carried out by brute force, enumerating the pairings between the amplitudes of two copies of $I_2$ and of the norm. This computation is lengthy and not very illuminating. For the symmetric bipartition, $N_A = N_B = \sqrt{N}$, it gives
\begin{equation}
    \mathrm{Var}\, \hat I_2 \simeq 2 N^{-2} + 16\, N^{-(2D + 1/2)} + 8\, N^{-3D} .
    \label{eq:var_I2_main}
\end{equation}
\begin{figure}
    \centering
    \includegraphics[width=\columnwidth]{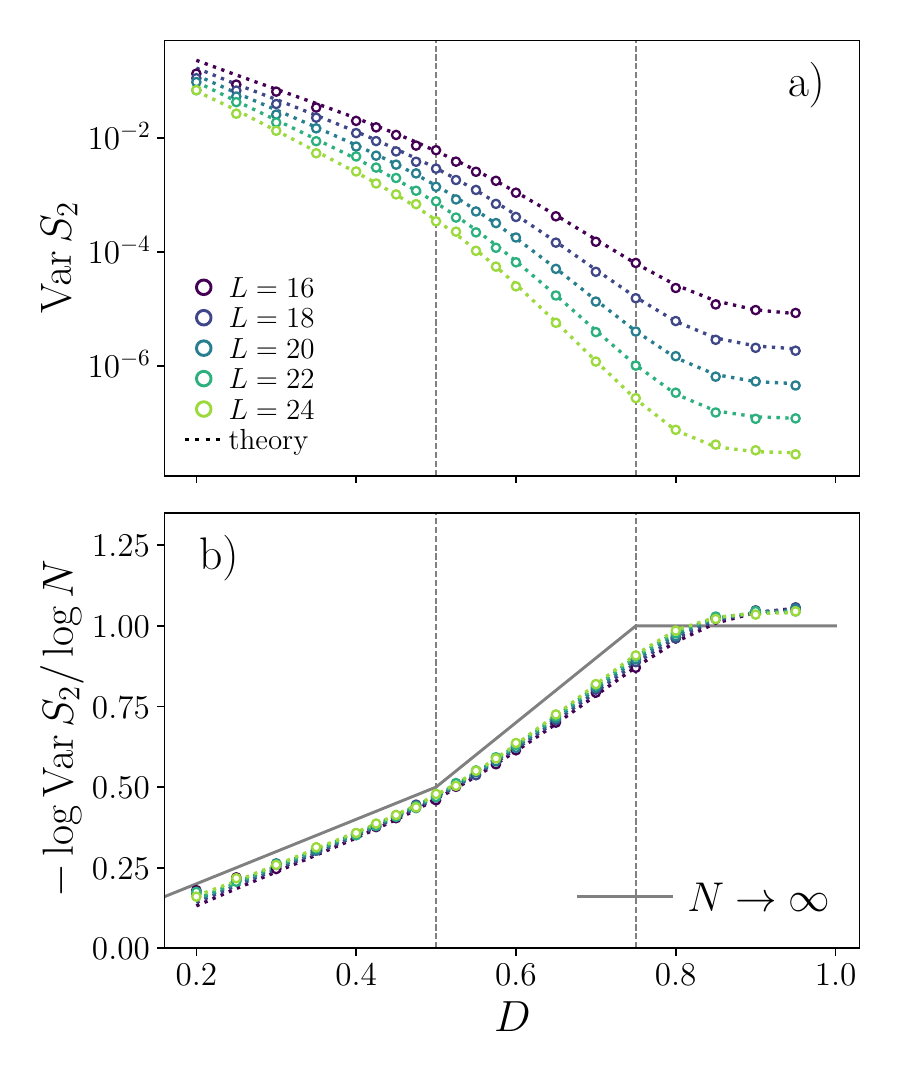}
    \caption{Fluctuations of the R\'enyi-2 entanglement entropy of SRPS for the symmetric bipartition, $N_A = N_B = \sqrt{N}$, for several system sizes $L$. a) Variance over the random realizations, $\mathrm{Var}\, S_2 = \mathrm{Var} \log I_2$, as a function of $D$ (symbols). The dotted lines show the prediction $\mathrm{Var}\, \hat I_2 / (\mathbb{E}\, \hat I_2)^2$, with $\mathrm{Var}\, \hat I_2$ given by Eq.~\eqref{eq:var_I2_main} and $\mathbb{E}\, \hat I_2$ measured. b) Scaling exponent $-\log \mathrm{Var}\, S_2 / \log N$ of the same data, with the finite-$N$ prediction (dotted lines). The grey line is the $N \to \infty$ limit, equal to $D$ for $D < 1/2$, $2D - 1/2$ for $1/2 < D < 3/4$, and $1$ for $D > 3/4$. The vertical dashed lines mark $D = 1/2$ and $D = 3/4$.}
    \label{fig:var}
\end{figure}

The computation of Eq.~\ref{eq:var_I2_main} is confirmed numerically in Fig.~\ref{fig:var}.

Equation~\eqref{eq:var_I2_main} gives three regimes. For $D > 3/4$, the fluctuations coincide with those of Haar-random states, $\mathrm{Var}\, \hat I_2 \simeq 2N^{-2}$~\cite{Giraud2007}. For $1/2 < D < 3/4$, they are dominated by the second term, although the mean still takes the Page value. For $D < 1/2$, the fluctuation decays as $N^{-D}$

Thus,
\begin{equation}
    \mathrm{Var}\, S_2 \simeq
    \begin{cases}
        \frac{1}{2}\, N^{-1} , & D > 3/4 , \\
        4\, N^{-(2D - 1/2)} , & 1/2 < D < 3/4 , \\
        2\, N^{-D} , & D < 1/2 ,
    \end{cases}
\end{equation}
so the fluctuations of $S_2$ vanish for any $D > 0$, providing evidence of the validity of the replica trick
method that the typical value coincides with the annealed one.

\section{Multifractal states}
\label{sec:multifractal}

We now extend these results to generic multifractal states, characterized by their multifractal spectrum $f(\alpha)$: writing $|\psi_j|^2 = N^{-\alpha_j}$, the number of configurations with $\alpha_j \simeq \alpha$ scales as $N^{f(\alpha)}$, and $\tau_q = \min_\alpha[q\alpha - f(\alpha)]$ is the Legendre transform of $f(\alpha)$~\cite{Halsey1986, Evers2008}. Being a Legendre transform, $\tau_q$ is concave, and, since $|\psi_j|^2 \le 1$, it is non-decreasing, while $D_q$ is non-increasing. 

We consider the ensemble
\begin{equation}
\label{eq:MF}
    \psi_j = \frac{\sigma_g\, g_j}{N^{\alpha_j/2}} ,
\end{equation}
where the $g_j$ are i.i.d.\ complex Gaussian variables with $\mathbb{E}|g_j|^2 = 1$, the $\alpha_j$ are i.i.d.\ random variables with probability density $\rho(\alpha) \propto N^{f(\alpha)-1}$, and $\sigma_g$ is fixed by $\mathbb{E}\,\|\psi\|^2 = 1$. These states have full support, $D_0 = 1$, and a set of fractal dimensions $D_q$ fixed by $f(\alpha)$, as for the eigenstates of random-matrix models with multifractal phases~\cite{KhaymovichKravtsov2021, KutlinKhaymovich2024}. We assume $f(\alpha)$ to be smooth, so that the averages over $\alpha$ can be evaluated with a saddle-point approximation,
\begin{equation}
\label{eq:saddle}
    \mathbb{E}_\alpha\big[N^{-n\alpha}\big] \simeq \sqrt{\frac{f''(\alpha_0)}{f''(\alpha_n)}}\; N^{-\tau_n - 1} ,
\end{equation}
with $f'(\alpha_0) = 0$ and $f'(\alpha_n) = n$. In particular, 
\begin{equation}
\begin{split}
    \mathbb{E}\, \IPR_q &= N\, q!\, \sigma_g^{2q}\, \mathbb{E}_\alpha\big[N^{-q\alpha}\big] \\
    &\simeq q!\, \sigma_g^{2q} \left[ \frac{f''(\alpha_0)}{f''(\alpha_q)} \right]^{1/2} N^{-\tau_q} .
\end{split}
\end{equation}

Now, we extend the $\Delta$-graph technique for the multifractal case. The expansion in canonical graphs, Eq.~\eqref{eq:Iq_graphs}, still holds, with the Bernoulli and Gaussian weights replaced by the averages over the amplitudes of Eq.~\eqref{eq:MF}. Since different edges of the skeleton correspond to different configurations, whose amplitudes are independent, the average factorizes over the edges,
\begin{equation}
    \mathbb{E}[G] = \prod_{e \in \mathrm{sk}(G)} m_e!\, \sigma_g^{2 m_e}\, \mathbb{E}_\alpha\big[N^{-m_e \alpha}\big] .
\end{equation}
For simplicity, we consider the symmetric bipartition, $N_A = N_B = N^{1/2}$. Using Eq.~\eqref{eq:saddle}, each graph contributes $K_G\, N^{-\chi_G}$, with
\begin{equation}
    K_G = \sigma_g^{2q} \prod_{e} m_e!\, \sqrt{\frac{f''(\alpha_0)}{f''(\alpha_{m_e})}}
\end{equation}
and
\begin{equation}
\label{eq:chi_mf}
    \chi_G = \frac{e_G - 1}{2} + \frac{\ell_G}{2} + \sum_{e} (m_e - 1)\, D_{m_e} ,
\end{equation}
where we used $\sum_e m_e = q$ and $\tau_m = (m-1) D_m$. As for the SRPS, the leading graphs are trees, $\ell_G = 0$, and we parametrize their number of edges as $e_G = q - s$, with $0 \le s \le q - 1$, so that $\sum_e (m_e - 1) = s$.

As for the case of fractal states, we need to identify the leading graphs, that dominate the sum. 

For $D_q \ge 1/2$, since $m_e \le q$ and $D_q$ is non-increasing, $D_{m_e} \ge D_q$ for all edges, and
\begin{equation}
    \chi_G \ge \frac{q-1}{2} + s \Big( D_q - \frac{1}{2} \Big) \ge \frac{q-1}{2} ,
\end{equation}
with equality only for $s = 0$. For $D_q < 1/2$ we need a sharper argument, based on the concavity of $\tau_q$. Since $\tau_q$ is concave with $\tau_1 = 0$, it satisfies $\tau_{a+1} + \tau_{b+1} \ge \tau_{a+b+1}$ for $a, b \ge 0$: concentrating the excess multiplicity of two edges on one of them does not increase $\chi_G$. Applying this inequality repeatedly, $\sum_e \tau_{m_e} \ge \tau_{s+1}$, and
\begin{equation}
    \chi_G \ge \frac{q-1}{2} + \tau_{s+1} - \frac{s}{2} .
\end{equation}
The right-hand side is concave in $s$, so that its minimum over $0 \le s \le q - 1$ is reached at one of the two endpoints. Combining the two cases,
\begin{equation}
\label{eq:chi_min_mf}
    \min_G \chi_G = \min\Big\{ \frac{q-1}{2},\, \tau_q \Big\} = (q-1) \min\Big\{ \frac{1}{2},\, D_q \Big\} .
\end{equation}

\begin{figure}[t]
    \centering
    \figfile{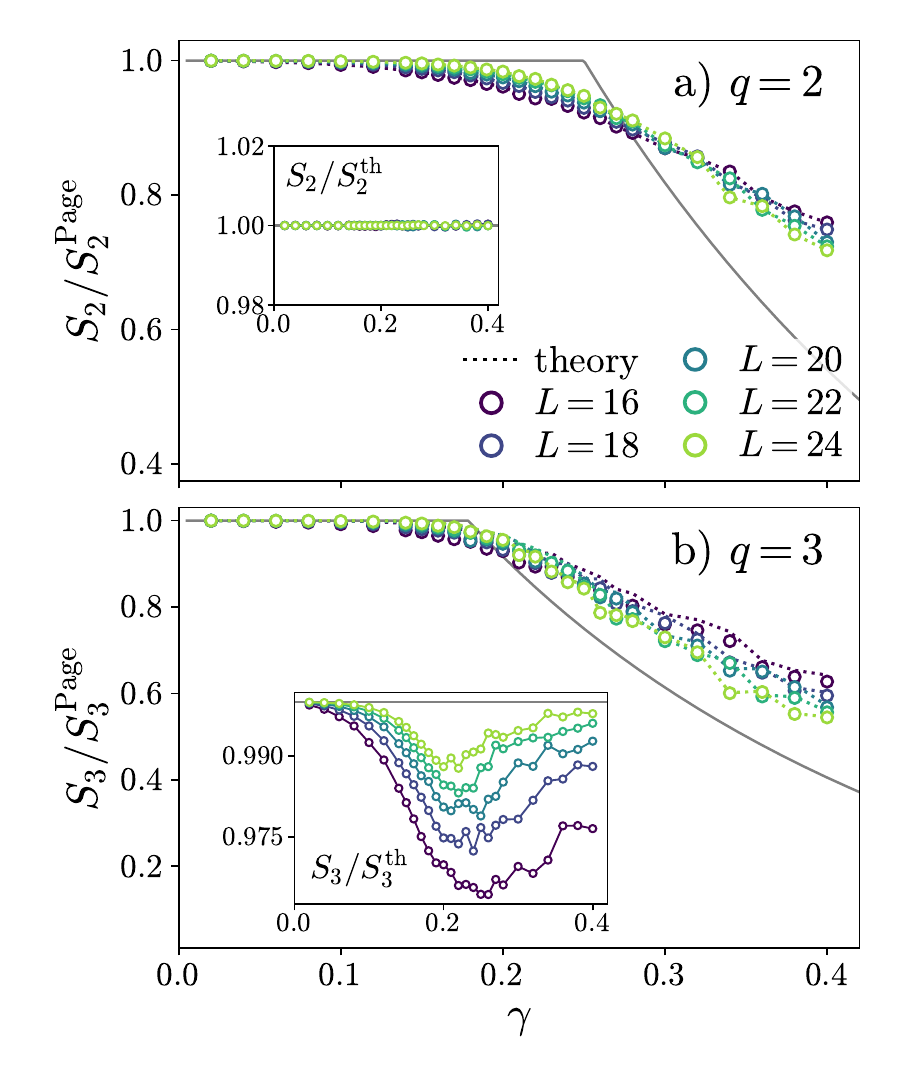}
    \caption{R\'enyi entropies a) $S_2$ and b) $S_3$ of multifractal states with the parabolic spectrum of Eq.~\eqref{eq:f_parabolic}, for $N_A = N_B = \sqrt{N}$ and several system sizes $L$, normalized by the Page value. Dotted lines: prediction of Eq.~\eqref{eq:Iq_interpolation}, evaluated with the numerical $\mathbb{E}\,\IPR_q$; for $q = 2$ it coincides with the exact relation of Ref.~\cite{Giraud2009}. Gray lines: limit $N \to \infty$, $\min(1, 2 D_q)$. Insets: ratio between the numerical entropy and the prediction, $S_q/S_q^{\mathrm{th}}$.}
    \label{fig:EE_multi}
\end{figure}

For $D_q > 1/2$, the leading graphs are the $C_q$ Catalan trees, with $K_G = (\sigma_g^2 [f''(\alpha_0)/f''(\alpha_1)]^{1/2})^q = 1$ by the normalization, so that $\mathbb{E}\, I_q \simeq C_q N_A^{-(q-1)}$, exactly as for the SRPS: the result is universal, and independent of the multifractal spectrum. The leading corrections are suppressed as $N^{-(D_2 - 1/2)}$. For $D_q < 1/2$, the leading graph is the melon, $s = q - 1$, realized by $N_A N_B = N$ index configurations, which gives $\mathbb{E}\, I_q \simeq \mathbb{E}\, \IPR_q$. At $D_q = 1/2$ the two endpoints contribute at the same order, while, for a strictly concave $\tau_q$, all the intermediate trees are suppressed by a positive power of $N$. The three regimes are thus summarized by the interpolation formula
\begin{equation}
\label{eq:Iq_interpolation}
    \mathbb{E}\, I_q \simeq C_q\, N_A^{-(q-1)} + \mathbb{E}\, \IPR_q , \qquad q \ge 2 ,
\end{equation}
valid at leading order for any $D_q$. For $q = 2$, Eq.~\eqref{eq:Iq_interpolation} coincides with the exact relation of Ref.~\cite{Giraud2009}, which holds for any ensemble with random phases and statistically equivalent components~\cite{Nakata2012}. The graph expansion extends it to all orders $q$, where the competition between the two terms is decided by the concavity of $\tau_q$, and identifies the threshold and the leading graphs. The R\'enyi entropy $S_q$ is therefore maximal for $D_q > 1/2$, and equal to the participation entropy, $S_q \simeq \frac{1}{1-q}\log \mathbb{E}\, \IPR_q = D_q \log N + \mathcal{O}(1)$, for $D_q < 1/2$. Since $D_q$ decreases with $q$, a multifractal state can thus have maximal R\'enyi entropies of low order and non-maximal ones of high order, with a crossover at the order $q^*$ at which $D_{q^*} = 1/2$.

This differs from the SRPS, for which $\tau_q$ is linear, so that at $D = 1/2$ all the trees contribute with the same exponent, giving the larger prefactor $b_q$ of Eq.~\eqref{eq:Iq_Dhalf}. For a weakly concave $\tau_q$, the suppression of the intermediate trees is weak, and the convergence to Eq.~\eqref{eq:Iq_interpolation} can be slow close to the transition.

\begin{figure}[t]
    \centering
    \figfile{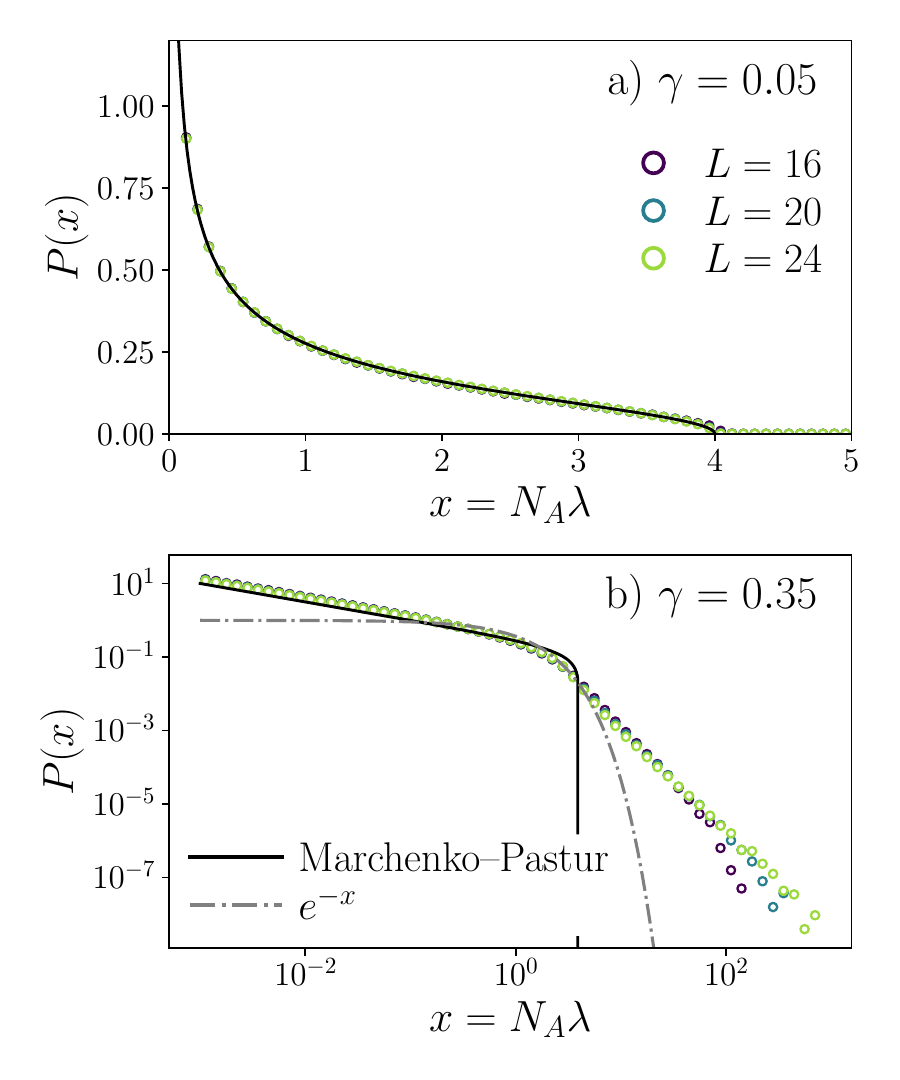}
    \caption{Spectrum of the reduced density matrix of multifractal states with the parabolic spectrum of Eq.~\eqref{eq:f_parabolic}, for $N_A = N_B = \sqrt{N}$ and several system sizes $L$: distribution of the rescaled eigenvalues $x = N_A \lambda$ for a) $\gamma = 0.05$, for which $D_q > 1/2$ for all $q$, and b) $\gamma = 0.35$, for which $D_q < 1/2$ for $q \ge 2$, on a logarithmic scale. Solid lines: Marchenko--Pastur law; dash-dotted line: exponential law $e^{-x}$, as for the SRPS with $D < 1/2$.}
    \label{fig:MF_eig}
\end{figure}

We test our prediction numerically, by considering the the case of parabolic spectrum
\begin{equation}
\label{eq:f_parabolic}
    f(\alpha) = 1 - \frac{(\alpha - 1 - \gamma)^2}{4\gamma} , \qquad \gamma > 0 ,
\end{equation}
the standard form of weak multifractality~\cite{Evers2008}, for which the $\alpha_j$ are Gaussian variables with mean $1 + \gamma$ and variance $2\gamma/\log N$. We restrict their distribution to $f(\alpha) \ge 0$, i.e.\ to $\alpha \ge \alpha_- = (1 - \sqrt{\gamma})^2$, since the configurations with $f(\alpha) < 0$ appear only in a vanishing fraction of the realizations. The fractal dimensions are then
\begin{equation}
\label{eq:Dq_parabolic}
    D_q =
    \begin{cases}
        1 - \gamma q , & 0 \le q \le 1/\sqrt{\gamma} , \\[2mm]
        \dfrac{q\, (1 - \sqrt{\gamma})^2}{q - 1} , & q > 1/\sqrt{\gamma} ,
    \end{cases}
\end{equation}
where the second branch is the termination of the spectrum at $\alpha_-$, and the threshold $D_q = 1/2$ is reached at $\gamma = 1/4$ for $q = 2$ and at $\gamma = (1 - 1/\sqrt{3})^2 \simeq 0.179$ for $q = 3$. Figure~\ref{fig:EE_multi} shows the R\'enyi entropies $S_2$ and $S_3$ as a function of $\gamma$, compared with Eq.~\eqref{eq:Iq_interpolation} evaluated with the numerical $\mathbb{E}\, \IPR_q$. For $q = 2$, data and prediction agree to order $10^{-3}$ for all $\gamma$, as expected from the exact relation of Ref.~\cite{Giraud2009}. For $q = 3$, the data agree with the prediction for $D_3 > 1/2$, and lie slightly below it close to and beyond the threshold, by a few percent, with a deviation that decreases with $L$. This is the contribution of the intermediate trees, which, for the weakly concave $\tau_q$ of the parabolic spectrum, are suppressed only by a small power of $N$. At the accessible sizes, the entropies are still far from their limit $\min(1, 2 D_q)$, but it is approaching as $L$ increses, see the insets in Fig.~\ref{fig:EE_multi}. 

\subsection{Spectrum of the reduced density matrix}

Multifractality is also visible in the spectrum of $\rho_A$, shown in Fig.~\ref{fig:MF_eig}. The bulk eigenvalues are of order $1/N_A = N^{-1/2}$. A configuration with a larger weight, $|\psi_j|^2 = N^{-\alpha} > 1/N_A$, i.e.\ with $\alpha < 1/2$, gives at leading order a separate eigenvalue, as for the SRPS below the threshold. For the parabolic spectrum, such configurations exist only if $\alpha_- < 1/2$, i.e.\ for $\gamma > (1 - 1/\sqrt{2})^2 \simeq 0.086$. Since $D_q \to D_\infty = \alpha_-$ for $q \to \infty$, this is also the condition for $D_q < 1/2$ at large $q$.

The two values of $\gamma$ in Fig.~\ref{fig:MF_eig} illustrate the two cases. For $\gamma = 0.05$, $D_q > 1/2$ for all $q$, and the spectrum follows the Marchenko--Pastur law, although the states are multifractal. For $\gamma = 0.35$, $D_q < 1/2$ for $q \ge 2$, and the Marchenko--Pastur bulk is supplemented by a heavy tail of large eigenvalues, one for each configuration with weight larger than $1/N_A$. Their number scales as $N^{f(\alpha)}$, so that, in terms of $x = N_A \lambda$, the tail is
\begin{equation}
    P(x) \propto \frac{N^{f(\alpha)}}{x} , \qquad \alpha = \frac{1}{2} - \frac{\log x}{\log N} .
\end{equation}
For the parabolic $f(\alpha)$ this is a log-normal tail, which at the accessible sizes is well described by an effective power law.

This differs from the SRPS in two ways. First, the bulk remains Marchenko--Pastur even for $D_2 < 1/2$, since the states have full support, $D_0 = 1$. Second, the tail is much heavier than the exponential law of the SRPS, which comes from a support of configurations with weights of the same order.

\subsection{von Neumann entropy.} 

Continuing to $q \to 1$ the leading term of $\mathbb{E}\, I_q$ in each regime, as for the SRPS, we obtain the von Neumann entropy. For $D_1 > 1/2$ the leading graphs are the Catalan trees, whose weight does not depend on the multifractal spectrum, and Eq.~\eqref{eq:Von_1} holds unchanged, $\mathbb{E}[S_1] \simeq \log N_A - 1/2$. For $D_1 < 1/2$ the leading graph is the melon, $\mathbb{E}\, I_q \simeq \mathbb{E}\, \IPR_q$, and, using $\partial_q \tau_q = \alpha_q$, $\alpha_1 = D_1$, and $d\alpha_q/dq = 1/f''(\alpha_q)$,
\begin{equation}
\label{eq:Von_mf}
\begin{split}
    \mathbb{E}[S_1] &\simeq -\partial_q\, \mathbb{E}\, \IPR_q \big|_{q=1} \\
    &= D_1 \log N - 1 + \gamma_{\mathrm{E}} + \frac{1}{2} \log \frac{f''(\alpha_0)}{f''(\alpha_1)} + \frac{f'''(\alpha_1)}{2 f''(\alpha_1)^2} ,
\end{split}
\end{equation}
which generalizes Eq.~\eqref{eq:Von_2}, recovered for a single fractal dimension, $D_1 = D$. Since $-\partial_q \IPR_q|_{q=1} = -\sum_j |\psi_j|^2 \log |\psi_j|^2$, Eq.~\eqref{eq:Von_mf} states that the entanglement entropy coincides with the participation entropy.

\section{Applications}\label{sec:application}
\begin{figure}
    \centering
    \includegraphics[width=\columnwidth]{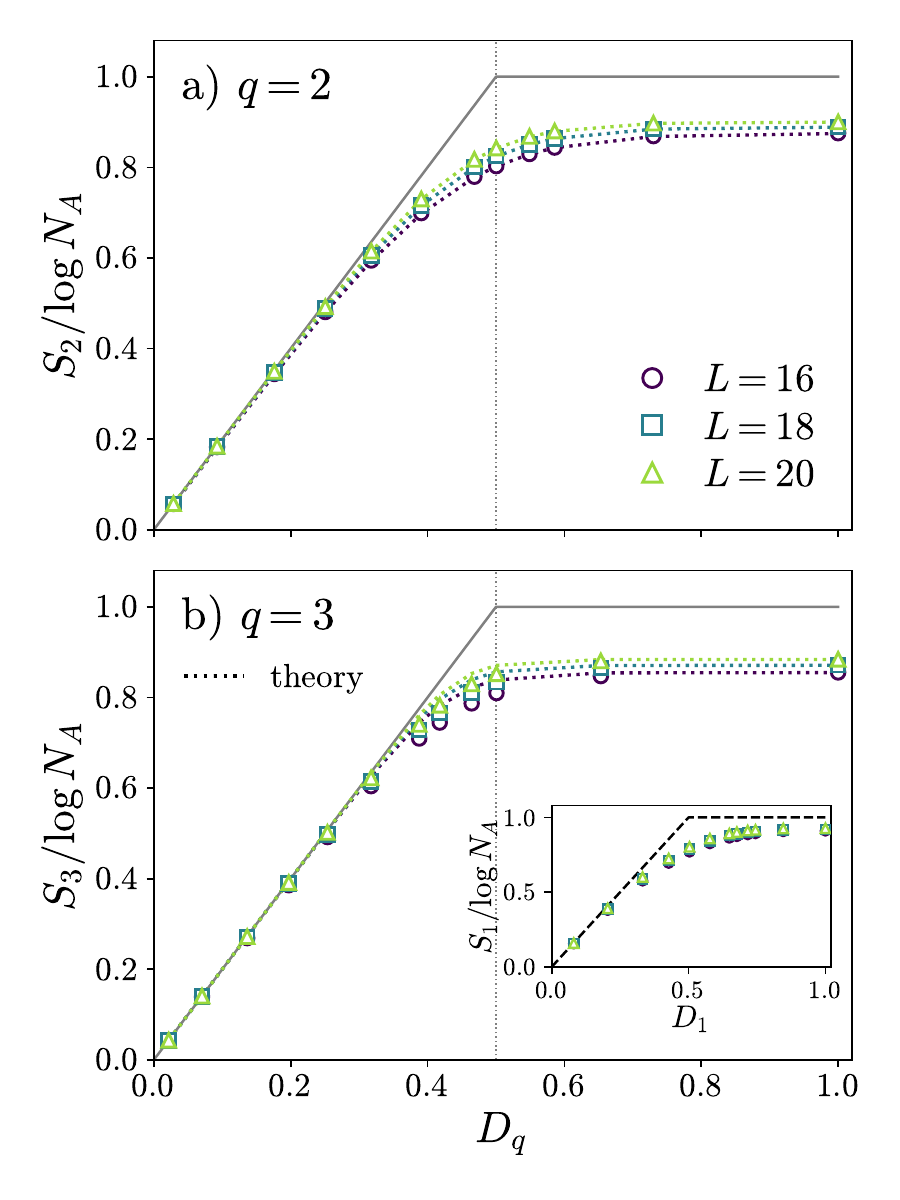}
    \caption{R\'enyi entropies of the states generated by the permutation circuit, for the bipartition into two halves, as a function of the fractal dimensions of the initial state $|\psi_0\rangle$, Eq.~\eqref{eq:Dq_binomial}, for $L = 16, 18, 20$. The circuit is a brickwork of random two-qubit permutation and phase gates, which keeps the IPR of $|\psi_0\rangle$ fixed. a) $S_2$ and b) $S_3$, with $S_q = -\log \mathbb{E}\, I_q/(q-1)$, averaged over random realizations of the circuit and long-times ($10^3 \le t \le 10^4$), where the entanglement has saturated. The dotted lines are the prediction of Eq.~\eqref{eq:Iq_interpolation}, $\mathbb{E}\, I_q \simeq C_q N_A^{-(q-1)} + \mathrm{IPR}_q$, with the exact $\mathrm{IPR}_q$ of $|\psi_0\rangle$. The solid gray lines are the limit $N \to \infty$, and the vertical dotted lines are guide for the eye for the threshold $D_q = 1/2$. Inset: von Neumann entropy $S_1$, compared with $\min(\log N_A, D_1 \log N)$ (dashed).}
    \label{fig:perm_circuit}
\end{figure}

In this section, we test our predictions on states generated by a quantum circuit, we consider $L$ qubits, $N = 2^L$, with initial state  given by
\begin{equation}
\begin{split}
    |\psi_0\rangle &= e^{-i b \sum_j X_j}\, |0\rangle^{\otimes L} \\
    &= \big( \cos b\, |0\rangle - i \sin b\, |1\rangle \big)^{\otimes L}.
\end{split}
\label{eq:psi0_circuit}
\end{equation}
We evolve $|\psi_0\rangle$ with a brickwork circuit of two-qubit gates acting on neighboring qubits. Each gate is a random permutation of the four local basis states~\cite{Bertini2025} followed by four independent random phases, so that it contains single- and two-qubit phase gates~\cite{Nakata2017}. Such gates map basis states onto basis states, so they permute the amplitudes of the state and multiply them by phases, and therefore leave the $IPR_q$ and its multifractal properties to be the same as the one of the initial state.

Since the initial state is a product state, its IPR in the computational basis is the product of the single-qubit ones, $\mathrm{IPR}_q^{(i)} = (1-p)^q + p^q$:
\begin{equation}
    \mathrm{IPR}_q = \prod_{i=1}^{L} \mathrm{IPR}_q^{(i)} = \big[ (1-p)^q + p^q \big]^L ,
\end{equation}
where $p = \sin^2 b$. Thus,
\begin{equation}
    D_q = -\frac{\log\big[ (1-p)^q + p^q \big]}{(q-1)\log 2} .
    \label{eq:Dq_binomial}
\end{equation}
In particular, $D_1 = (-p \log p - (1-p)\log(1-p))/\log 2$ is the rescaled binary entropy. Since $D_q$ depends non-trivially on $q$, the state is multifractal, although it is not entangled: its weights form the binomial measure, a textbook example of multifractality~\cite{Halsey1986}, also found in the eigenstates of spin chains~\cite{AtasBogomolny2012}.

To compute the multifractal spectrum $f(\alpha)$, we count the configurations with $|\psi_j|^2 = N^{-\alpha}$. The weight of a configuration depends only on its number $k$ of qubits in the state $|1\rangle$, $|\psi_j|^2 = (1-p)^{L-k} p^k$, and the total weight of the $\binom{L}{k}$ configurations with the same $k$ is the binomial distribution $\binom{L}{k} (1-p)^{L-k} p^k$~\cite{GDT2021}. Writing $k = xL$, the $\binom{L}{xL} \simeq N^{h(x)/\log 2}$ configurations with $xL$ ones all have $|\psi_j|^2 = N^{-\alpha}$, with
\begin{equation}
    \alpha = -\frac{(1-x)\log(1-p) + x \log p}{\log 2} .
\end{equation}
Inverting for $x$,
\begin{equation}
    x(\alpha) = \frac{\alpha - \alpha_-}{\alpha_+ - \alpha_-} , \qquad
    \alpha_- = -\frac{\log(1-p)}{\log 2} ,\quad
    \alpha_+ = -\frac{\log p}{\log 2}.
\end{equation}

The number of configurations with $|\psi_j|^2 = N^{-\alpha}$ is then the number of configurations with $x(\alpha) L$ ones. By Stirling's formula, up to polynomial correction in $L$,
\begin{equation}
    \binom{L}{xL} \simeq e^{L\, h(x)} = 2^{L\, h(x)/\log 2} = N^{h(x)/\log 2} ,
\end{equation}
where we used $N = 2^L$. Comparing with the definition $N^{f(\alpha)}$ of the multifractal spectrum gives
\begin{equation}
    f(\alpha) = \frac{h\big(x(\alpha)\big)}{\log 2} = \frac{1}{\log 2}\, h\!\left( \frac{\alpha - \alpha_-}{\alpha_+ - \alpha_-} \right) .
    \label{eq:falpha_binomial}
\end{equation}.

This is the Legendre transform of $\tau_q = (q-1) D_q$. The spectrum is concave and symmetric about $\alpha_0 = (\alpha_- + \alpha_+)/2$, where $f(\alpha_0) = 1$, so that the support is the full Hilbert space.

The parameter $b$ controls the ergodic properties of the state: it interpolates between a localized state, $D_q \to 0$ for $b \to 0$, and the flat state at $b = \pi/4$, where $D_q = 1$ for all $q$.

Figure~\ref{fig:perm_circuit} shows the bipartitite R\'enyi entropies $S_2$ and $S_3$, for the state obtained by evolving $|\psi_0\rangle$ to long times, averaged over many realizations of the circuit and over a long time window. We plot $S_q$ as a function of the fractal dimension $D_q$ of the initial state, Eq.~\eqref{eq:Dq_binomial}, together with the prediction of Eq.~\eqref{eq:Iq_interpolation} and its limit for $N \to \infty$. The numerical data agree well with the prediction, and approach the limiting curve as $L$ increases.

Finally, the inset of Fig.~\ref{fig:perm_circuit}~b) shows the von Neumann entropy $S_1$. We use again $S_1 = -\partial_q I_q|_{q=1}$. For $D_1 < 1/2$, the purity is dominated by the melon graph, $\mathbb{E}\, I_q \simeq \mathbb{E}\, \mathrm{IPR}_q$, so that
\begin{equation}
    \mathbb{E}\, S_1 \simeq -\partial_q\, \mathbb{E}\, \mathrm{IPR}_q \big|_{q=1} = D_1 \log N.
\end{equation}

For $D_1 > 1/2$, instead, the Catalan trees dominate and the von Neumann entropy takes the Page value, $\log N_A - 1/2$. The circuit thus provides a simple dynamical protocol to prepare states with tunable fractal dimensions: although the gates never change the IPR of the initial product state, its entanglement grows and saturates at the value fixed by these dimensions, $S_q \simeq \min(\log N_A, D_q \log N)$, maximal for $D_q > 1/2$ and set by the participation entropy for $D_q < 1/2$. Fractality is therefore invisible to the long-time entanglement as long as $D_q > 1/2$, as for the random fractal states of the previous sections.


\section{Conclusions}
\label{sec:conclusions}

In Ref.~\cite{Ivan_2020}, we showed that the entanglement of a fractal state is bounded by its fractal dimensions, $S_q \le \min(\log N_A, D_q \log N)$, and that sparse random pure states saturate this bound at leading order. In this work, we have computed their entanglement beyond the leading order, including the prefactors, and extended the results to multifractal states. For sparse random pure states, the moments of the reduced density matrix are given by a sum over $\Delta$-graphs, Eq.~\eqref{eq:Iq_graphs}, which we evaluated for any order $q$ and any bipartition $N_A = N^{1/s}$. For $D > 1/s$, the entanglement is maximal and universal: the leading graphs are the Catalan trees, the reduced density matrix follows the Marchenko--Pastur law, and the R\'enyi and von Neumann entropies take their Page values. For $D < 1/s$, the entanglement is set by the support: the leading graph is the melon, the spectrum is exponential, and $S_1 \simeq D \log N - 1 + \gamma_{\mathrm{E}}$, with a constant that depends on the distribution of the amplitudes. At the threshold, all the tree graphs contribute, with a prefactor $b_q$ larger than both $C_q$ and $q!$. The sample-to-sample fluctuations vanish for any $D > 0$, so that annealed and quenched entropies coincide; for $q = 2$, their scaling reveals a second scale, $D = 3/4$, below which the fluctuations are larger than those of Haar-random states, although the mean still takes the Page value.

For multifractal states, the purities interpolate between the Page value and the participation ratio, $\mathbb{E}\, I_q \simeq C_q N_A^{-(q-1)} + \mathbb{E}\, \IPR_q$, which reduces to the exact relation of Ref.~\cite{Giraud2009} for $q = 2$. The threshold is at $D_q = 1/2$, so that a multifractal state can have maximal R\'enyi entropies of low order and non-maximal ones of high order. When the state has configurations with weight larger than $1/N_A$, the entanglement spectrum develops a heavy tail on top of the Marchenko--Pastur bulk, and the von Neumann entropy crosses over from the Page value to the participation entropy at $D_1 = 1/2$. As an application, we showed that circuits of random permutation and phase gates, which preserve the fractal dimensions of a multifractal product state, drive its entanglement to the value predicted by these results, $S_q \simeq \min(\log N_A, D_q \log N)$.

These results explain why fractal states with $D > 1/2$ cannot be distinguished from Haar-random states by their entanglement, consistently with the frame-potential analysis in Ref.~\cite{GDT2026}, which shows that the same states form approximate state designs. Fractality remains visible in observables that are diagonal in the fractal basis, in the corrections to the Page value, which scale as $N^{-(D - 1/2)}$, in the fluctuations of the purity, and, for multifractal states, in the R\'enyi entropies of high order and in the tail of the entanglement spectrum.

Several questions remain open. On the technical side, an extension of the $\Delta$-graph technique to the fluctuations of $I_q$ for generic $q$ would complete the picture. On the physical side, it is natural to include correlations between the amplitudes, such as the spatial correlations in the computational basis that characterize the eigenstates of local Hamiltonians, and constraints such as energy or particle-number conservation, which modify the entanglement of ergodic states~\cite{VidmarRigol2017, BianchiPRXQ2022}. Finally, since the permutation circuits prepare multifractal states with tunable fractal dimensions, and R\'enyi entropies are accessible with randomized measurements~\cite{Elben2023}, the threshold $D_q = 1/2$ could be observed in current quantum processors.

\begin{acknowledgments}
We thank Piotr Sierant, Sthitadhi Roy, and Lev Vidmar for helpful and stimulating discussions. We also thank the organizers of the program ``Quantum Matter beyond Ergodicity and Thermalization'' and the International Institute of Physics (IIP) in Natal, where part of this work was done, for their hospitality. I.M.K. acknowledges support by the French National Research Agency (ANR) under the France 2030 program, 
in subprograms "Choose France for Science", reference ``ANR-25-CFFS-0019'', and 
the TIRIS (Toulouse Initiative for Research's Impact on Society) Blockbuster Programme, reference ``ANR-22-EXES-0015'', the Occitanie region, the European Regional Development Fund (ERDF), and the European Union NextGenerationEU.
\end{acknowledgments}

$\quad $
\appendix

\section{Multifractal ensemble}
\label{app:MF}

For the ensemble of Eq.~\eqref{eq:MF}, the density of the $\alpha_j$ is $\rho(\alpha) = N^{f(\alpha) - 1}/\int d\alpha\, N^{f(\alpha)-1}$, so that the number of sites with $\alpha_j \simeq \alpha$ is $N \rho(\alpha)\, d\alpha \sim N^{f(\alpha)}\, d\alpha$. Since every site carries a finite $\alpha_j$, $f(\alpha_0) = D_0 = 1$, with $f'(\alpha_0) = 0$. The saddle-point approximation of $\int d\alpha\, N^{f(\alpha) - 1 - n\alpha}$ around $\alpha_n$, normalized by the saddle point of $\int d\alpha\, N^{f(\alpha)-1}$ around $\alpha_0$, gives Eq.~\eqref{eq:saddle}. The normalization $\mathbb{E}\,\|\psi\|^2 = N \sigma_g^2\, \mathbb{E}_\alpha[N^{-\alpha}] = 1$, with $\tau_1 = 0$, fixes
\begin{equation}
    \sigma_g = \Big( \frac{f''(\alpha_0)}{f''(\alpha_1)} \Big)^{-1/4} .
\end{equation}
The norm concentrates: expanding $\|\psi\|^{2q}$ with the multinomial theorem, the leading terms have $q$ distinct sites, which give $\mathbb{E}\,\|\psi\|^{2q} \simeq N^{\underline{q}}/N^q \to 1$, while a site with multiplicity two is suppressed by $N^{-\tau_2}$, so that the corrections are of order $q^2/N$ and $N^{-\tau_2}$. As for the SRPS, this justifies the use of unnormalized states for the averages, but not for the fluctuations, which in our numerical tests are always computed for normalized states. If $f(\alpha)$ has a negative part, it describes configurations that appear only in a vanishing fraction of the realizations; in numerical tests, it is convenient to cut the spectrum where $f(\alpha) = 0$, so that annealed and typical averages coincide~\cite{GDT2026}.

\bibliography{Ref}

\end{document}